\documentclass[12pt]{article}
\usepackage{amsfonts}
\usepackage{caption}
\usepackage{enumerate}
\usepackage{CJK}
\usepackage{booktabs}
\usepackage{graphicx,psfrag,color}
\usepackage{fancyhdr}
\usepackage{amsmath,amsthm,amssymb}
\usepackage{mathrsfs}
\usepackage[authoryear,round]{natbib}
\setcitestyle{aysep={},citesep={;}}
\usepackage{threeparttable}
\usepackage{multirow}
\usepackage{hyperref}
\usepackage{bm}
\usepackage{indentfirst}
\usepackage{epsfig, graphics, lscape, amsbsy, amstext}
\usepackage{float}
\usepackage{placeins}
\usepackage{authblk} 
\newtheorem{theorem}{THEOREM}
\newtheorem{corollary}{COROLLARY}
\newtheorem{remark}{REMARK}
\newtheorem{lemma}{LEMMA}

\usepackage{setspace}

\makeatletter
\renewcommand{\@maketitle}{%
  \newpage\null\vskip -0.8em
  \begingroup
    \centering
    \setstretch{1.1}%
    \let\footnote\thanks
    {\LARGE\@title\par}%
    \vskip 0.8em
    {\normalsize\@author\par}%
  \endgroup
  \vskip 0.4em
}
\makeatother

\usepackage{algorithmic}
\setkeys{ALG}{linenodelimiter=.}
\usepackage{algorithm}

\DeclareMathOperator*{\argmin}{arg\,min}
\newtheorem{assumption}{\unskip}[section]

\begin{document}
\title{Online Expectile Regression and Heteroscedasticity Detection via Weight Substitution}
\author[a]{Ke Zhang}
\author[b]{Wensheng Zhu\thanks{Corresponding author. Email wszhu@nenu.edu.cn}}
\affil[a]{School of Statistics and Mathematics, Shandong University of Finance and Economics, Jinan, 250014, China}
\affil[b]{KLAS and School of Mathematics and Statistics, Northeast Normal University, Changchun, 130024, China}
\date{}
\maketitle

\begin{abstract}
Online updating provides an efficient approach to streaming data and large datasets using current observations and historical summaries. The expectile loss is not twice differentiable at zero except at the mean level. Unlike smoothing approaches to quantile and Huber regression, we are the first to use weight substitution to address this difficulty in online expectile regression and heteroscedasticity detection. In low dimensions, weight substitution yields an explicit expression for the updated estimator at each subsequent batch, substantially reducing computation time. In high dimensions, weight substitution and matrix factorization together reduce each update to penalized least squares on augmented data. Theoretically, we establish the validity of weight substitution and obtain asymptotic normality and consistent covariance estimation in low dimensions, together with estimation and prediction error bounds in high dimensions. These results hold under conditions requiring only the first batch size to diverge. Furthermore, we provide the first approach to heteroscedasticity detection for streaming data under the linear scale model of heteroscedasticity. Simulations show statistical accuracy comparable to offline fitting with reduced computation time. Applications to the Seoul Bike Sharing Demand and American Gut Project datasets illustrate online inference and variable selection.
\end{abstract}

\begingroup
\footnotesize\setstretch{1}
\par\endgroup
\clearpage

\section{Introduction}
Streaming data arise in biomedical studies, financial transactions and sensor networks, where observations become available sequentially. As data accumulate, storing historical observations and repeatedly fitting models to all available data become increasingly costly. Online updating methods have therefore been developed to perform estimation and inference using the current batch and summary statistics of historical data. \citet{schifano2016online} developed online updating procedures for linear models and estimating equations. For generalized linear models, \citet{luo2020renewable} proposed renewable estimation and incremental inference. In addition, \citet{wang2022renewable} constructed weighted quadratic objectives from batch specific estimates. \citet{chen2024renewable} combined the current batch loss with a quadratic approximation to the historical loss to accommodate heterogeneous streams. For losses without sufficient differentiability, smoothing techniques have been used to develop renewable estimators for quantile and Huber regression \citep{jiang2022renewable,jiang2024renewable}.

Expectile regression uses asymmetric least squares to characterize covariate effects at different locations of the conditional response distribution \citep{newey1987asymmetric,efron1991regression}. For $\tau\in(0,1)$, the expectile $e_\tau(Z)$ of a random variable $Z$ minimizes $\mathbb{E}\{\eta_\tau(Z-m)\}$ over $m$, where $\eta_\tau(t)=|\tau-I(t<0)|t^2/2$. The case $\tau=1/2$ gives the mean, and other levels assign unequal weights to positive and negative residuals. The loss is convex and continuously differentiable, but is not twice differentiable at zero for $\tau\ne1/2$. In high dimensions, \citet{gu2016high} developed sparse asymmetric least squares (SALES) regression and coupled sparse asymmetric least squares (COSALES) regression, which distinguishes mean and scale effects even when their active sets overlap. \citet{li2024inference} used the weighted least squares representation for debiased inference. For streaming data, \citet{pan2024renewable} proposed a renewable estimator based on the alternating direction method of multipliers (ADMM). Its asymptotic theory requires the sample size of every batch to diverge.

In this paper, we address the lack of second order differentiability of the expectile loss through weight substitution and establish asymptotic theory that requires only the first batch size to diverge. Unlike the smoothing approaches to quantile and Huber regression \citep{jiang2022renewable,jiang2024renewable}, we evaluate the residual weights using the available coefficient estimates and hold them fixed during each update. This yields a quadratic loss without smoothing the expectile loss. In low dimensions, explicit updates avoid repeated iterative optimization and reduce computation for both streaming data and large datasets processed in batches. In high dimensions, weight substitution and matrix factorization together reduce each update to a penalized least squares problem on augmented data. We control the weight substitution error to establish asymptotic normality and consistent covariance estimation in low dimensions and estimation and prediction error bounds in high dimensions. We further extend the method to joint mean and scale estimation under the linear scale model of heteroscedasticity \citep{gu2016high}. This extension identifies covariates that contribute to heteroscedasticity, including those that also affect the conditional mean. We are the first to consider this heteroscedasticity detection problem for streaming data.

In summary, our main contributions are as follows. (i)~We are the first to use weight substitution to address the lack of second order differentiability in online expectile regression and establish its theoretical validity. (ii)~In low dimensions, explicit update formulas substantially reduce computation time when processing streaming data and large datasets. (iii)~In high dimensions, weight substitution and matrix factorization together reduce the update to a penalized least squares problem on augmented data. (iv)~We also provide the first approach to heteroscedasticity detection for streaming data under the linear scale model of heteroscedasticity.

The remainder of the paper is organized as follows. Section~\ref{en:methodology} presents the weight substitution approach to online expectile regression in low and high dimensions, together with its extension to heteroscedasticity detection. Section~\ref{en:theory} establishes asymptotic normality for the low dimensional estimators and derives error bounds for high dimensional penalized estimators. Section~\ref{en:simulation} evaluates the statistical and computational performance of the proposed methods through simulation studies. Section~\ref{en:real-data} illustrates the methods through analyses of the Seoul Bike Sharing Demand and American Gut Project datasets. Section~6 concludes with a discussion.
\section{Methodology}\label{en:methodology}
In this section, we develop a weight substitution approach to online expectile regression in low and high dimensions. The method is then extended to heteroscedasticity detection.

\subsection{Online expectile regression}\label{en:homogeneous-stream-method}
Suppose that data arrive sequentially in batches $D_1,D_2,\ldots,D_b$. Batch $D_j$ contains $n_j$ observations $(y_{ji},\boldsymbol{x}_{ji})$, where $y_{ji}$ is the response and $\boldsymbol{x}_{ji}\in\mathbb{R}^p$ is the covariate vector. After $b$ batches, the cumulative sample size is $N_b=\sum_{j=1}^{b}n_j$. Our aim is to update the regression estimator as each new batch arrives, using only the current observations and summary statistics retained from earlier batches.

For a fixed expectile level $\tau\in(0,1)$, consider the linear model
\begin{align*}
y_{ji}=\boldsymbol{x}_{ji}^{\top}\boldsymbol{\beta}+\epsilon_{ji},
\qquad j=1,\ldots,b,\quad i=1,\ldots,n_j,
\end{align*}
where $\boldsymbol{\beta}\in\mathbb{R}^p$ is the unknown coefficient vector and $e_{\tau}(\epsilon_{ji}\mid\boldsymbol{x}_{ji})=0$. For notational simplicity, we omit the dependence of $\boldsymbol{\beta}$ on $\tau$. In matrix notation, write $D_j=\{\boldsymbol{Y}_j,\boldsymbol{X}_j\}$, where $\boldsymbol{Y}_j=(y_{j1},\ldots,y_{jn_j})^{\top}$ and $\boldsymbol{X}_j\in\mathbb{R}^{n_j\times p}$ has $i$-th row $\boldsymbol{x}_{ji}^{\top}$. We define the residual weights by
\begin{align*}
w_{ji}(\boldsymbol{\beta})=|\tau-I(y_{ji}-\boldsymbol{x}_{ji}^{\top}\boldsymbol{\beta}<0)|,
\qquad
W_j(\boldsymbol{\beta})=\operatorname{diag}\{w_{j1}(\boldsymbol{\beta}),\ldots,w_{jn_j}(\boldsymbol{\beta})\}.
\end{align*}
The first batch estimator is
\begin{align*}
\hat{\boldsymbol{\beta}}_1
=\argmin_{\boldsymbol{\beta}\in\mathbb{R}^p}
\frac{1}{N_1}(\boldsymbol{Y}_1-\boldsymbol{X}_1\boldsymbol{\beta})^{\top}
W_1(\boldsymbol{\beta})
(\boldsymbol{Y}_1-\boldsymbol{X}_1\boldsymbol{\beta}).
\end{align*}
We compute this estimator by iteratively reweighted least squares (IRLS) \citep{efron1991regression}.

The expectile loss $\eta_\tau(t)$ is not twice differentiable at $t=0$ for $\tau\ne1/2$, so the renewable estimation framework \citep{luo2020renewable} does not apply directly. However, at $\tau=1/2$ the estimator reduces to least squares and permits exact online updating through cumulative cross products. For $\tau\ne1/2$, the loss is a weighted sum of squared residuals with weights depending on $\boldsymbol{\beta}$. This observation motivates weight substitution, which evaluates the weights at available estimates and holds them fixed during each update.

Weight substitution yields a quadratic objective function, so the estimator at each online update can be obtained in closed form without the smoothing used in renewable quantile and Huber regression \citep{jiang2022renewable,jiang2024renewable}. Specifically, for $b\geq2$, we evaluate the current weights at $\hat{\boldsymbol{\beta}}_{b-1}$ and retain the historical weights at $\hat{\boldsymbol{\beta}}_j$ for $j<b$. This gives the online estimator
\begin{align}\label{en:online-quadratic-loss}
\begin{aligned}
\hat{\boldsymbol{\beta}}_b
=\argmin_{\boldsymbol{\beta}\in\mathbb{R}^p}
&\frac{1}{N_b}\sum_{j=1}^{b-1}(\boldsymbol{Y}_j-\boldsymbol{X}_j\boldsymbol{\beta})^{\top}
W_j(\hat{\boldsymbol{\beta}}_j)
(\boldsymbol{Y}_j-\boldsymbol{X}_j\boldsymbol{\beta})\\
&+\frac{1}{N_b}(\boldsymbol{Y}_b-\boldsymbol{X}_b\boldsymbol{\beta})^{\top}
W_b(\hat{\boldsymbol{\beta}}_{b-1})
(\boldsymbol{Y}_b-\boldsymbol{X}_b\boldsymbol{\beta}).
\end{aligned}
\end{align}
Historical information needed for updating is summarized by
\begin{align*}
\hat{J}_{b-1}=\sum_{j=1}^{b-1}\boldsymbol{X}_j^{\top}W_j(\hat{\boldsymbol{\beta}}_j)\boldsymbol{X}_j,
\qquad
\hat{L}_{b-1}=\sum_{j=1}^{b-1}\boldsymbol{X}_j^{\top}W_j(\hat{\boldsymbol{\beta}}_j)\boldsymbol{Y}_j.
\end{align*}
The estimator in~\eqref{en:online-quadratic-loss} can then be written in the recursive form
\begin{align*}
\hat{\boldsymbol{\beta}}_b
={}&\bigl\{\hat{J}_{b-1}+\boldsymbol{X}_b^{\top}W_b(\hat{\boldsymbol{\beta}}_{b-1})\boldsymbol{X}_b\bigr\}^{-1}
\bigl\{\hat{L}_{b-1}+\boldsymbol{X}_b^{\top}W_b(\hat{\boldsymbol{\beta}}_{b-1})\boldsymbol{Y}_b\bigr\}.
\end{align*}
Since $\hat{J}_b\in\mathbb{R}^{p\times p}$ and $\hat{L}_b\in\mathbb{R}^p$ have dimensions independent of $N_b$, the storage required for historical information remains fixed as data accumulate. After each update, these summaries are renewed using the current batch weights evaluated at $\hat{\boldsymbol{\beta}}_b$. Retaining $\hat{\boldsymbol{\beta}}_b$, $\hat{J}_b$, and $\hat{L}_b$ is sufficient for subsequent updates, without storing or revisiting historical observations. Algorithm~\ref{en:online-homogeneous} summarizes the procedure.

\begin{algorithm}[!htbp]
\caption{Online Expectile Estimation}\label{en:online-homogeneous}
\begin{algorithmic}[1]
\STATE \textbf{Input.} Streaming datasets $D_1,\dots,D_b,\dots$ and expectile level $\tau$.
\STATE \textbf{Initialization.} Compute $\hat{\boldsymbol{\beta}}_1$ by IRLS using $D_1$. Set $\hat{J}_1=\boldsymbol{X}_1^{\top}W_1(\hat{\boldsymbol{\beta}}_1)\boldsymbol{X}_1$ and $\hat{L}_1=\boldsymbol{X}_1^{\top}W_1(\hat{\boldsymbol{\beta}}_1)\boldsymbol{Y}_1$.
\STATE \textbf{For} $b=2,3,\dots$, \textbf{do}
\STATE $\quad$Read $D_b$ and compute
$\hat{\boldsymbol{\beta}}_b=\{\hat{J}_{b-1}+\boldsymbol{X}_b^{\top}W_b(\hat{\boldsymbol{\beta}}_{b-1})\boldsymbol{X}_b\}^{-1}
\{\hat{L}_{b-1}+\boldsymbol{X}_b^{\top}W_b(\hat{\boldsymbol{\beta}}_{b-1})\boldsymbol{Y}_b\}$.
\STATE $\quad$Update $\hat{J}_b=\hat{J}_{b-1}+\boldsymbol{X}_b^{\top}W_b(\hat{\boldsymbol{\beta}}_b)\boldsymbol{X}_b$ and $\hat{L}_b=\hat{L}_{b-1}+\boldsymbol{X}_b^{\top}W_b(\hat{\boldsymbol{\beta}}_b)\boldsymbol{Y}_b$.
\STATE $\quad$Store $\hat{\boldsymbol{\beta}}_b$, $\hat{J}_b$, and $\hat{L}_b$, and discard $D_b$ from memory.
\STATE \textbf{End}
\STATE \textbf{Output.} $\hat{\boldsymbol{\beta}}_b$, $b=1,2,3,\dots$.
\end{algorithmic}
\end{algorithm}

\subsection{High dimensional estimation for expectile regression}\label{en:high-dimensional-method}
We now consider high dimensional expectile regression with a sparse coefficient vector $\boldsymbol{\beta}$. A penalty is incorporated into the expectile loss to perform estimation and variable selection simultaneously. For the first batch $D_1$, the penalized estimator is
\begin{align*}
\tilde{\boldsymbol{\beta}}_1
=\argmin_{\boldsymbol{\beta}\in\mathbb{R}^p}
\frac{1}{N_1}(\boldsymbol{Y}_1-\boldsymbol{X}_1\boldsymbol{\beta})^{\top}
W_1(\boldsymbol{\beta})(\boldsymbol{Y}_1-\boldsymbol{X}_1\boldsymbol{\beta})
+\sum_{k=1}^{p}p_{\lambda_1}(|\beta_k|),
\end{align*}
where $p_{\lambda}(\cdot)$ is a penalty function. This estimator can be computed using the SALES algorithm \citep{gu2016high} or the iterative local adaptive majorize minimization (I-LAMM) algorithm \citep{fan2018ilamm}.

The weighted loss in~\eqref{en:online-quadratic-loss} is quadratic and hence twice continuously differentiable in $\boldsymbol{\beta}$. Motivated by the renewable estimation framework \citep{luo2020renewable}, we fix the current batch weights at $\tilde{\boldsymbol{\beta}}_{b-1}$ for $b\geq2$. Adding the historical quadratic term and penalty to the current batch loss yields
\begin{align}
\tilde{\boldsymbol{\beta}}_b
=\argmin_{\boldsymbol{\beta}\in\mathbb{R}^p}
&\frac{1}{N_b}(\boldsymbol{Y}_b-\boldsymbol{X}_b\boldsymbol{\beta})^{\top}
W_b(\tilde{\boldsymbol{\beta}}_{b-1})(\boldsymbol{Y}_b-\boldsymbol{X}_b\boldsymbol{\beta})\nonumber\\
&+\frac{1}{N_b}(\boldsymbol{\beta}-\tilde{\boldsymbol{\beta}}_{b-1})^{\top}
\tilde{J}_{b-1}^{\boldsymbol{\beta}}(\boldsymbol{\beta}-\tilde{\boldsymbol{\beta}}_{b-1})
+\sum_{k=1}^{p}p_{\lambda_b}(|\beta_k|),\label{en:online-penalized-loss}
\end{align}
where $\tilde{J}_{b-1}^{\boldsymbol{\beta}}=\sum_{j=1}^{b-1}\boldsymbol{X}_j^{\top}W_j(\tilde{\boldsymbol{\beta}}_j)\boldsymbol{X}_j$ summarizes the historical information.

The two quadratic terms in~\eqref{en:online-penalized-loss} can be combined into a single least squares loss. Specifically, let $\tilde{M}_{b-1}^{\boldsymbol{\beta}}\in\mathbb{R}^{p\times p}$ satisfy $\tilde{J}_{b-1}^{\boldsymbol{\beta}}=(\tilde{M}_{b-1}^{\boldsymbol{\beta}})^{\top}\tilde{M}_{b-1}^{\boldsymbol{\beta}}$. The historical quadratic term can then be written as $N_b^{-1}\|\tilde{M}_{b-1}^{\boldsymbol{\beta}}\tilde{\boldsymbol{\beta}}_{b-1}-\tilde{M}_{b-1}^{\boldsymbol{\beta}}\boldsymbol{\beta}\|_2^2$. Combining this representation with the weighted current batch loss gives the augmented design matrix and response vector
\begin{align*}
\boldsymbol{X}_b^\star=
\begin{pmatrix}
W_b(\tilde{\boldsymbol{\beta}}_{b-1})^{1/2}\boldsymbol{X}_b\\
\tilde{M}_{b-1}^{\boldsymbol{\beta}}
\end{pmatrix},
\qquad
\boldsymbol{Y}_b^\star=
\begin{pmatrix}
W_b(\tilde{\boldsymbol{\beta}}_{b-1})^{1/2}\boldsymbol{Y}_b\\
\tilde{M}_{b-1}^{\boldsymbol{\beta}}\tilde{\boldsymbol{\beta}}_{b-1}
\end{pmatrix}.
\end{align*}
The online estimator can equivalently be written as
\begin{align*}
\tilde{\boldsymbol{\beta}}_b
=\argmin_{\boldsymbol{\beta}\in\mathbb{R}^p}
\frac{1}{N_b}\|\boldsymbol{Y}_b^\star-\boldsymbol{X}_b^\star\boldsymbol{\beta}\|_2^2
+\sum_{k=1}^{p}p_{\lambda_b}(|\beta_k|).
\end{align*}
The augmented data have $n_b+p$ rows, including $p$ rows that summarize the historical information. Algorithm~\ref{online variable selection} summarizes the online updates.

\begin{remark}
If $\tilde{J}_{b-1}^{\boldsymbol{\beta}}$ is positive semidefinite, we may take $\tilde{M}_{b-1}^{\boldsymbol{\beta}}=(\tilde{J}_{b-1}^{\boldsymbol{\beta}})^{1/2}$, its symmetric positive semidefinite square root. When $\tilde{J}_{b-1}^{\boldsymbol{\beta}}$ is positive definite, we use its upper triangular Cholesky factor, which typically requires less computation than forming $(\tilde{J}_{b-1}^{\boldsymbol{\beta}})^{1/2}$.
\end{remark}

\begin{algorithm}[!hbp]
\caption{Online High dimensional Expectile Estimation}\label{online variable selection}
\begin{algorithmic}[1]
\STATE \textbf{Input.} Streaming datasets $D_1,D_2,\ldots$, expectile level $\tau$, and penalties $p_{\lambda_b}$, $b\geq1$.
\STATE \textbf{Initialization.} Compute $\tilde{\boldsymbol{\beta}}_1$ using $D_1$ and set $\tilde{J}_1^{\boldsymbol{\beta}}=\boldsymbol{X}_1^{\top}W_1(\tilde{\boldsymbol{\beta}}_1)\boldsymbol{X}_1$.
\STATE \textbf{For} $b=2,3,\dots$, \textbf{do}
\STATE $\quad$Read $D_b$, compute $W_b(\tilde{\boldsymbol{\beta}}_{b-1})$, and factor $\tilde{J}_{b-1}^{\boldsymbol{\beta}}=(\tilde{M}_{b-1}^{\boldsymbol{\beta}})^{\top}\tilde{M}_{b-1}^{\boldsymbol{\beta}}$.
\STATE $\quad$Form $(\boldsymbol{X}_b^\star,\boldsymbol{Y}_b^\star)$ and compute $\tilde{\boldsymbol{\beta}}_b$ by penalized least squares.
\STATE $\quad$Update $\tilde{J}_b^{\boldsymbol{\beta}}=\tilde{J}_{b-1}^{\boldsymbol{\beta}}+\boldsymbol{X}_b^{\top}W_b(\tilde{\boldsymbol{\beta}}_b)\boldsymbol{X}_b$.
\STATE $\quad$Store $\tilde{\boldsymbol{\beta}}_b$ and $\tilde{J}_b^{\boldsymbol{\beta}}$, and discard $D_b$ from memory.
\STATE \textbf{End}
\STATE \textbf{Output.} $\tilde{\boldsymbol{\beta}}_b$, $b=1,2,3,\dots$.
\end{algorithmic}
\end{algorithm}

\subsection{Detecting heteroscedasticity}
In streaming data analysis, it is also important to identify covariates that contribute to heteroscedasticity. For this purpose, we consider the linear scale model of heteroscedasticity \citep{gu2016high},
\begin{align}\label{hetero}
y_{ji} = \boldsymbol{x}_{ji}^\top \boldsymbol{\gamma}
    + \left(\boldsymbol{x}_{ji}^\top \boldsymbol{\omega}\right)\epsilon_{ji},
    \qquad j=1,\ldots,b, \quad i=1,\ldots,n_j,
\end{align}
where $\boldsymbol{\gamma},\boldsymbol{\omega}\in\mathbb{R}^p$ and $\boldsymbol{x}_{ji}^{\top}\boldsymbol{\omega}>0$. The errors $\epsilon_{ji}$ are i.i.d., independent of the covariates, and have mean zero. The conditional mean and expectile satisfy
\begin{align*}
\mathbb{E}(y_{ji}\mid\boldsymbol{x}_{ji})=\boldsymbol{x}_{ji}^{\top}\boldsymbol{\gamma},
\qquad
e_{\tau}(y_{ji}\mid\boldsymbol{x}_{ji})=\boldsymbol{x}_{ji}^{\top}(\boldsymbol{\gamma}+\boldsymbol{\psi}),
\end{align*}
where $\boldsymbol{\psi}=\boldsymbol{\omega}e_{\tau}(\epsilon_{ji})$ and $\boldsymbol{\beta}=\boldsymbol{\gamma}+\boldsymbol{\psi}$, with dependence on $\tau$ omitted. For $e_\tau(\epsilon_{ji})\ne0$, $\boldsymbol{\psi}$ and $\boldsymbol{\omega}$ have the same support. Nonzero components of $\boldsymbol{\psi}$ therefore identify covariates contributing to heteroscedasticity, including those that also affect the conditional mean.

In low dimensions, Algorithm~\ref{en:online-homogeneous} provides the online expectile estimator $\hat{\boldsymbol{\beta}}_b$, while the cumulative least squares estimator of $\boldsymbol{\gamma}$ is $\hat{\boldsymbol{\gamma}}_b=(\sum_{j=1}^{b}\boldsymbol{X}_j^{\top}\boldsymbol{X}_j)^{-1}\sum_{j=1}^{b}\boldsymbol{X}_j^{\top}\boldsymbol{Y}_j$. The estimator of $\boldsymbol{\psi}$ is then $\hat{\boldsymbol{\psi}}_b=\hat{\boldsymbol{\beta}}_b-\hat{\boldsymbol{\gamma}}_b$.

In high dimensions, both $\boldsymbol{\gamma}$ and $\boldsymbol{\psi}$ are assumed to be sparse. We estimate them jointly with separate penalties, allowing their active sets to overlap. The initial estimator based on the first batch $D_1$ is obtained from the penalized COSALES regression \citep{gu2016high},
\begin{align*}
(\tilde{\boldsymbol{\gamma}}_1,\tilde{\boldsymbol{\psi}}_1)
={}&\argmin_{\boldsymbol{\gamma},\boldsymbol{\psi}\in\mathbb{R}^p}
\frac{1}{N_1}(\boldsymbol{Y}_1-\boldsymbol{X}_1\boldsymbol{\gamma}-\boldsymbol{X}_1\boldsymbol{\psi})^{\top}
W_1(\boldsymbol{\gamma}+\boldsymbol{\psi})
(\boldsymbol{Y}_1-\boldsymbol{X}_1\boldsymbol{\gamma}-\boldsymbol{X}_1\boldsymbol{\psi})\\
&+\frac{1}{2N_1}\|\boldsymbol{Y}_1-\boldsymbol{X}_1\boldsymbol{\gamma}\|_2^2
+\sum_{k=1}^{p}p_{\lambda_1}(|\gamma_k|)
+\sum_{k=1}^{p}p_{\lambda_1}(|\psi_k|).
\end{align*}
The corresponding expectile coefficient estimate is $\tilde{\boldsymbol{\beta}}_1=\tilde{\boldsymbol{\gamma}}_1+\tilde{\boldsymbol{\psi}}_1$.

For $b\geq2$, let $H_{b-1}=\sum_{j=1}^{b-1}\boldsymbol{X}_j^{\top}\boldsymbol{X}_j$ summarize the historical information for the mean component. The corresponding summary for the expectile component is $\tilde{J}_{b-1}^{\boldsymbol{\gamma}+\boldsymbol{\psi}}=\sum_{j=1}^{b-1}\boldsymbol{X}_j^{\top}W_j(\tilde{\boldsymbol{\beta}}_j)\boldsymbol{X}_j$, where $\tilde{\boldsymbol{\beta}}_j=\tilde{\boldsymbol{\gamma}}_j+\tilde{\boldsymbol{\psi}}_j$. As in Section~\ref{en:high-dimensional-method}, the current batch weights are fixed at $\tilde{\boldsymbol{\beta}}_{b-1}$. Incorporating the historical quadratic terms and penalties yields
\begin{align}\label{en:hetero-joint-estimator}
(\tilde{\boldsymbol{\gamma}}_b,\tilde{\boldsymbol{\psi}}_b)
={}&\argmin_{\boldsymbol{\gamma},\boldsymbol{\psi}\in\mathbb{R}^p}
\frac{1}{N_b}(\boldsymbol{Y}_b-\boldsymbol{X}_b\boldsymbol{\gamma}-\boldsymbol{X}_b\boldsymbol{\psi})^{\top}
W_b(\tilde{\boldsymbol{\beta}}_{b-1})
(\boldsymbol{Y}_b-\boldsymbol{X}_b\boldsymbol{\gamma}-\boldsymbol{X}_b\boldsymbol{\psi})\nonumber\\
&+\frac{1}{N_b}(\boldsymbol{\gamma}+\boldsymbol{\psi}-\tilde{\boldsymbol{\beta}}_{b-1})^{\top}
\tilde{J}_{b-1}^{\boldsymbol{\gamma}+\boldsymbol{\psi}}
(\boldsymbol{\gamma}+\boldsymbol{\psi}-\tilde{\boldsymbol{\beta}}_{b-1})\nonumber\\
&+\frac{1}{2N_b}\|\boldsymbol{Y}_b-\boldsymbol{X}_b\boldsymbol{\gamma}\|_2^2
+\frac{1}{2N_b}(\boldsymbol{\gamma}-\tilde{\boldsymbol{\gamma}}_{b-1})^{\top}
H_{b-1}(\boldsymbol{\gamma}-\tilde{\boldsymbol{\gamma}}_{b-1})\nonumber\\
&+\sum_{k=1}^{p}p_{\lambda_b}(|\gamma_k|)+\sum_{k=1}^{p}p_{\lambda_b}(|\psi_k|).
\end{align}

\noindent To express~\eqref{en:hetero-joint-estimator} in augmented data form, let $M_{b-1}^{\mathrm H}\in\mathbb{R}^{p\times p}$ satisfy $\tilde{J}_{b-1}^{\boldsymbol{\gamma}+\boldsymbol{\psi}}=(M_{b-1}^{\mathrm H})^{\top}M_{b-1}^{\mathrm H}$. Similarly, let $L_{b-1}\in\mathbb{R}^{p\times p}$ satisfy $H_{b-1}=L_{b-1}^{\top}L_{b-1}$. The augmented design matrix and response vector are
\begin{align*}
\boldsymbol{X}_b^{\mathrm H,\star}=
\begin{pmatrix}
W_b(\tilde{\boldsymbol{\beta}}_{b-1})^{1/2}\boldsymbol{X}_b&W_b(\tilde{\boldsymbol{\beta}}_{b-1})^{1/2}\boldsymbol{X}_b\\
M_{b-1}^{\mathrm H}&M_{b-1}^{\mathrm H}\\
\boldsymbol{X}_b/\sqrt{2}&\boldsymbol{0}_{n_b\times p}\\
L_{b-1}/\sqrt{2}&\boldsymbol{0}_{p\times p}
\end{pmatrix},
\qquad
\boldsymbol{Y}_b^{\mathrm H,\star}=
\begin{pmatrix}
W_b(\tilde{\boldsymbol{\beta}}_{b-1})^{1/2}\boldsymbol{Y}_b\\
M_{b-1}^{\mathrm H}\tilde{\boldsymbol{\beta}}_{b-1}\\
\boldsymbol{Y}_b/\sqrt{2}\\
L_{b-1}\tilde{\boldsymbol{\gamma}}_{b-1}/\sqrt{2}
\end{pmatrix}.
\end{align*}
Writing $\boldsymbol{\theta}=(\boldsymbol{\gamma}^{\top},\boldsymbol{\psi}^{\top})^{\top}$, the joint estimator admits the equivalent representation
\begin{align*}
(\tilde{\boldsymbol{\gamma}}_b,\tilde{\boldsymbol{\psi}}_b)
=\argmin_{\boldsymbol{\gamma},\boldsymbol{\psi}\in\mathbb{R}^p}
\frac{1}{N_b}\|\boldsymbol{Y}_b^{\mathrm H,\star}-\boldsymbol{X}_b^{\mathrm H,\star}\boldsymbol{\theta}\|_2^2
+\sum_{k=1}^{p}p_{\lambda_b}(|\gamma_k|)
+\sum_{k=1}^{p}p_{\lambda_b}(|\psi_k|).
\end{align*}
The joint formulation involves $2(n_b+p)$ rows and $2p$ coefficients, with the historical information summarized by $2p$ rows. Algorithm~\ref{en:online-hetero-high-dimensional} summarizes the online updates.
\begin{algorithm}[!htbp]
\caption{Online High Dimensional Heteroscedasticity Detection}\label{en:online-hetero-high-dimensional}
\begin{algorithmic}[1]
\STATE \textbf{Input.} Streaming datasets $D_1,D_2,\ldots$, expectile level $\tau$, and penalties $p_{\lambda_b}$, $b\geq1$.
\STATE \textbf{Initialization.} Obtain $\tilde{\boldsymbol{\gamma}}_1$ and $\tilde{\boldsymbol{\psi}}_1$ as above. Set $\tilde{\boldsymbol{\beta}}_1=\tilde{\boldsymbol{\gamma}}_1+\tilde{\boldsymbol{\psi}}_1$, $H_1=\boldsymbol{X}_1^{\top}\boldsymbol{X}_1$, and $\tilde{J}_1^{\boldsymbol{\gamma}+\boldsymbol{\psi}}=\boldsymbol{X}_1^{\top}W_1(\tilde{\boldsymbol{\beta}}_1)\boldsymbol{X}_1$.
\STATE \textbf{For} $b=2,3,\dots$, \textbf{do}
\STATE $\quad$Read $D_b$, compute $W_b(\tilde{\boldsymbol{\beta}}_{b-1})$, and factor $\tilde{J}_{b-1}^{\boldsymbol{\gamma}+\boldsymbol{\psi}}=(M_{b-1}^{\mathrm H})^{\top}M_{b-1}^{\mathrm H}$ and $H_{b-1}=L_{b-1}^{\top}L_{b-1}$.
\STATE $\quad$Form $(\boldsymbol{X}_b^{\mathrm H,\star},\boldsymbol{Y}_b^{\mathrm H,\star})$ and solve the corresponding penalized least squares problem to obtain $\tilde{\boldsymbol{\gamma}}_b$ and $\tilde{\boldsymbol{\psi}}_b$.
\STATE $\quad$Set $\tilde{\boldsymbol{\beta}}_b=\tilde{\boldsymbol{\gamma}}_b+\tilde{\boldsymbol{\psi}}_b$ and update $H_b=H_{b-1}+\boldsymbol{X}_b^{\top}\boldsymbol{X}_b$ and $\tilde{J}_b^{\boldsymbol{\gamma}+\boldsymbol{\psi}}=\tilde{J}_{b-1}^{\boldsymbol{\gamma}+\boldsymbol{\psi}}+\boldsymbol{X}_b^{\top}W_b(\tilde{\boldsymbol{\beta}}_b)\boldsymbol{X}_b$.
\STATE $\quad$Store $\tilde{\boldsymbol{\gamma}}_b$, $\tilde{\boldsymbol{\psi}}_b$, $H_b$, and $\tilde{J}_b^{\boldsymbol{\gamma}+\boldsymbol{\psi}}$, and discard $D_b$ from memory.
\STATE \textbf{End}
\STATE \textbf{Output.} $\tilde{\boldsymbol{\gamma}}_b$, $\tilde{\boldsymbol{\psi}}_b$, $b=1,2,3,\dots$.
\end{algorithmic}
\end{algorithm}

\section{Theoretical properties}\label{en:theory}
This section establishes asymptotic normality and consistent covariance estimation in low dimensions, together with estimation and prediction error bounds in high dimensions. The analysis controls the error induced by weight substitution.

\subsection{Asymptotic properties in low dimensions}\label{en:homogeneous-stream-theory}
The following assumptions are imposed on the errors and covariates.

\begin{assumption}\label{en:error-density}
There exists a constant $c_1>0$ such that
$\sup_{x\in\mathbb{R}} f_{\epsilon_{ji}}(x)<c_1$ and $E|\epsilon_{ji}|^4<\infty$.
\end{assumption}

\begin{assumption}\label{en:design-matrix}
There exists a constant $c_2>0$ such that $\|\boldsymbol{x}_{ji}\|_2<c_2$. Moreover, for every $b$, there exists a constant $c_3>0$ such that
$\lambda_{\min}\left( \frac{1}{N_b}\sum_{j=1}^{b}\boldsymbol{X}_j^{\top}\boldsymbol{X}_j \right)>c_3$,
where $\lambda_{\min}(\cdot)$ denotes the smallest eigenvalue of a matrix.
\end{assumption}

\begin{lemma}\label{en:weight-bound}
Suppose that
$\|\hat{\boldsymbol{\beta}}-\boldsymbol{\beta}\|_2=O_p(K)$
and that Assumptions~\ref{en:error-density} and~\ref{en:design-matrix} hold. Then, for every $b$,
\begin{align*}
\frac{\left|\operatorname{tr}\left\{
W_b(\hat{\boldsymbol{\beta}})-W_b(\boldsymbol{\beta})
\right\}\right|}{n_b}
=O_p(K).
\end{align*}
\end{lemma}

The error bound in Lemma~\ref{en:weight-bound} provides a theoretical justification for weight substitution. The following theorem establishes asymptotic normality and consistent covariance estimation for the online estimator.

\begin{theorem}\label{en:homogeneous-asymptotic-normality}
Suppose that Assumptions~\ref{en:error-density} and~\ref{en:design-matrix} hold, $n_1\to\infty$, and $n_b=o(N_{b-1}^{\,2})$ for every $b\geq2$. Then
\begin{align*}
\sqrt{N_b}\bigl(\hat{\boldsymbol{\beta}}_b-\boldsymbol{\beta}\bigr)
\xrightarrow{d}
N\left(
\boldsymbol{0},
\boldsymbol{D}^{-1}\boldsymbol{V}\boldsymbol{D}^{-1}
\right),
\end{align*}
where the matrices are defined by $\boldsymbol{D}=\mathbb{E}\!\left[\boldsymbol{x}\boldsymbol{x}^{\top}\left|\tau-I\!\left(y-\boldsymbol{x}^{\top}\boldsymbol{\beta}<0\right)\right|\right]$ and $\boldsymbol{V}=\mathbb{E}\!\left[\boldsymbol{x}\boldsymbol{x}^{\top}\left|\tau-I\!\left(y-\boldsymbol{x}^{\top}\boldsymbol{\beta}<0\right)\right|^2\left(y-\boldsymbol{x}^{\top}\boldsymbol{\beta}\right)^2\right]$. Consistent estimators of $\boldsymbol{D}$ and $\boldsymbol{V}$ are, respectively, $\widehat{\boldsymbol{D}}_b=\frac{1}{N_b}\sum_{j=1}^{b}\boldsymbol{X}_j^{\top}W_j(\hat{\boldsymbol{\beta}}_j)\boldsymbol{X}_j$ and $\widehat{\boldsymbol{V}}_b=\frac{1}{N_b}\sum_{j=1}^{b}\boldsymbol{X}_j^{\top}W_j(\hat{\boldsymbol{\beta}}_j)^2E_j(\hat{\boldsymbol{\beta}}_j)^2\boldsymbol{X}_j$, where $E_j(\hat{\boldsymbol{\beta}}_j)$ is the diagonal matrix formed from the residual vector $\boldsymbol{Y}_j-\boldsymbol{X}_j\hat{\boldsymbol{\beta}}_j$.
\end{theorem}

\begin{remark}
Theorem~\ref{en:homogeneous-asymptotic-normality} requires only the first batch size to diverge. Subsequent batch sizes may remain bounded or diverge, provided that $n_b=o(N_{b-1}^{\,2})$. This condition is mild for streaming applications, since it allows $n_b$ to be of the same order as $N_{b-1}$.
\end{remark}
The following corollary applies the asymptotic representation underlying Theorem~\ref{en:homogeneous-asymptotic-normality} to the scale effect estimator, accounting for the dependence between the expectile and mean estimators.

\begin{corollary}\label{en:scale-effect-asymptotic-normality}
In model~\eqref{hetero}, suppose that Assumptions~\ref{en:error-density} and~\ref{en:design-matrix} hold, $n_1\to\infty$, and $n_b=o(N_{b-1}^{\,2})$ for every $b\geq2$. Let $\hat{\boldsymbol{\psi}}_b=\hat{\boldsymbol{\beta}}_b-\hat{\boldsymbol{\gamma}}_b$. Then
\begin{align*}
\sqrt{N_b}(\hat{\boldsymbol{\psi}}_b-\boldsymbol{\psi})
\xrightarrow{d}N(\boldsymbol{0},\boldsymbol{\Sigma}_{\psi}),
\end{align*}
where $\boldsymbol{\Sigma}_{\psi}=\boldsymbol{D}^{-1}\boldsymbol{V}\boldsymbol{D}^{-1}+\boldsymbol{D}_{0.5}^{-1}\boldsymbol{V}_{0.5}\boldsymbol{D}_{0.5}^{-1}-\boldsymbol{D}^{-1}\boldsymbol{C}_{\tau,0.5}\boldsymbol{D}_{0.5}^{-1}-\boldsymbol{D}_{0.5}^{-1}\boldsymbol{C}_{\tau,0.5}^{\top}\boldsymbol{D}^{-1}$. With $\boldsymbol{D}$ and $\boldsymbol{V}$ defined as in Theorem~\ref{en:homogeneous-asymptotic-normality}, the remaining matrices are \mbox{$\boldsymbol{D}_{0.5}=\frac{1}{2}\mathbb{E}[\boldsymbol{x}\boldsymbol{x}^{\top}]$}, \mbox{$\boldsymbol{V}_{0.5}=\frac{1}{4}\mathbb{E}[\boldsymbol{x}\boldsymbol{x}^{\top}r_{0.5}^{\,2}]$}, and \mbox{$\boldsymbol{C}_{\tau,0.5}=\frac{1}{2}\mathbb{E}[\boldsymbol{x}\boldsymbol{x}^{\top}w_{\tau}r_{\tau}r_{0.5}]$}, where $r_{\tau}=y-\boldsymbol{x}^{\top}\boldsymbol{\beta}$, $r_{0.5}=y-\boldsymbol{x}^{\top}\boldsymbol{\gamma}$, and \mbox{$w_{\tau}=|\tau-I(r_{\tau}<0)|$}. An estimator of the covariance matrix $\boldsymbol{\Sigma}_{\psi}$ is then obtained by replacing these population matrices with their empirical counterparts, following the construction in Theorem~\ref{en:homogeneous-asymptotic-normality}.
\end{corollary}

\subsection{Error bounds in high dimensions}\label{en:high-dimensional-theory}
Consider the estimators in Section~\ref{en:high-dimensional-method}. Let
$S=\operatorname{supp}(\boldsymbol\beta)$ and $|S|=s$. Fix the expectile level $\tau\in(0,1)$ and write
$w_\tau(t)=|\tau-I(t<0)|$, $\underline\tau=\min\{\tau,1-\tau\}$, and $\bar\tau=\max\{\tau,1-\tau\}$.
Let $\Sigma=\mathbb E(\boldsymbol x_{ji}\boldsymbol x_{ji}^{\top})$. In this subsection, the following assumptions replace those used in the low dimensional analysis.

\begin{assumption}\label{en:high-dimensional-errors}
The pairs $(\boldsymbol x_{ji},\epsilon_{ji})$ are independent and identically distributed, and the batch sizes are predetermined.
For the expectile regression model in Section~\ref{en:homogeneous-stream-method}, assume additionally that
$\mathbb E\{w_\tau(\epsilon_{ji})\epsilon_{ji}\mid\boldsymbol x_{ji}\}=0$ almost surely.
The errors $\epsilon_{ji}$ are subgaussian. Their conditional densities satisfy $\sup_{\boldsymbol x,t}f_{\epsilon_{ji}\mid\boldsymbol x_{ji}}(t\mid\boldsymbol x)\leq c_1$ for some fixed constant $c_1<\infty$.
\end{assumption}

\begin{assumption}\label{en:high-dimensional-design}
The design vectors $\boldsymbol x_{ji}$ are subgaussian and have a common covariance matrix $\Sigma$ satisfying $c_4\leq\lambda_{\min}(\Sigma)\leq\lambda_{\max}(\Sigma)\leq c_5$, where $c_4,c_5>0$ are fixed constants.
\end{assumption}

\begin{assumption}\label{en:high-dimensional-penalty}
For the penalty function introduced in Section~\ref{en:high-dimensional-method}, define $\rho_\lambda(t)=p_\lambda(|t|)$. The penalty is separable, and $\rho_\lambda$ satisfies the following conditions.
\begin{enumerate}[(i)]
\setlength{\itemsep}{0pt}
\setlength{\parsep}{0pt}
\item $\rho_\lambda(0)=0$, and $\rho_\lambda$ is symmetric about zero.
\item $\rho_\lambda$ is nondecreasing on the nonnegative real line.
\item $\rho_\lambda(t)/t$ is nonincreasing for $t>0$.
\item $\rho_\lambda(t)$ is differentiable for $t\ne0$ and subdifferentiable at $t=0$, with $\lim_{t\to0+}\rho_\lambda'(t)=\lambda L$ for a fixed constant $L>0$.
\item There exists a fixed constant $\mu\geq0$ such that $\rho_\lambda(t)+\mu t^2/2$ is convex and $\kappa:=2\underline\tau c_4-\frac{3\mu}{4}>0$.
\end{enumerate}
\end{assumption}

\begin{remark}
Assumption~\ref{en:high-dimensional-design} gives \mbox{$\max_{1\leq j\leq b,\,1\leq i\leq n_j}\|\boldsymbol x_{ji}\|_\infty=O_p(K_x)$} with $K_x=\sqrt{\log(N_b\vee p)}$. The regularity conditions on $\rho_\lambda$ in Assumption~\ref{en:high-dimensional-penalty} follow the standard conditions for nonconvex penalties \citep{loh2015regularized}. These conditions cover commonly used penalties, including Lasso, smoothly clipped absolute deviation (SCAD), and minimax concave penalty (MCP). The constant $\mu$ controls the degree of nonconvexity. The restriction $\kappa>0$ holds automatically for the Lasso and can be satisfied for SCAD and MCP by choosing suitable shape parameters.
\end{remark}

For the following theorem, assume that $\boldsymbol\beta$ and $\tilde{\boldsymbol\beta}_j$, $j=1,\ldots,b$, belong to the $\ell_1$ ball $\{\boldsymbol u\in\mathbb R^p\,\vert\,\|\boldsymbol u\|_1\leq R\}$, where $R>0$ may depend on $N_1$ and $p$.

\begin{theorem}\label{en:high-dimensional-bounds}
Suppose that Assumptions~\ref{en:high-dimensional-errors}--\ref{en:high-dimensional-penalty} hold, $b=o(\log N_b)$, and $p,N_1\to\infty$.
Let $\|\boldsymbol\beta\|_0=s$. Assume that
\begin{align*}
N_1\geq CR^2\log p,\qquad
\frac{K_x^3s^2\sqrt{\log p}}{\sqrt{N_1}}=o(1),\qquad
\frac{K_xs n_j\sqrt{\log p}}{N_{j-1}\sqrt{N_j}}=o(1),
\quad j=2,\ldots,b.
\end{align*}
There exist positive constants $C_{\lambda,1},\ldots,C_{\lambda,b}$ such that, with
$\lambda_j=C_{\lambda,j}\sqrt{\log p/N_j}$, the following bounds hold simultaneously for all $j=1,\ldots,b$ with probability at least $1-p^{-2}$:
\begin{align*}
\|\tilde{\boldsymbol\beta}_j-\boldsymbol\beta\|_1
\leq c_1^{(j)}s\lambda_j,\quad
\|\tilde{\boldsymbol\beta}_j-\boldsymbol\beta\|_2
\leq c_2^{(j)}\sqrt{s}\lambda_j,\quad
\frac1{N_j}\sum_{k=1}^j
\|\boldsymbol X_k(\tilde{\boldsymbol\beta}_j-\boldsymbol\beta)\|_2^2
\leq c_3^{(j)}s\lambda_j^2.
\end{align*}
\end{theorem}

\begin{remark}\label{en:high-dimensional-batch-remark}
The batch size condition allows $n_j=o\{N_{j-1}^2/(K_{x}^2s^2\log p)\}$, which includes $n_j=O(N_{j-1})$. The error constants may depend on the batch index because each update uses the preceding estimate. The condition $b=o(\log N_b)$ controls error accumulation. The sample size condition permits $R=O(1/\lambda_1)$, as in the analysis of regularized $M$ estimators \citep{loh2015regularized}.
\end{remark}

For heteroscedasticity detection based on~\eqref{en:hetero-joint-estimator}, fix $\tau\ne1/2$ and let
$S_1=\operatorname{supp}(\boldsymbol\gamma)$ and
$S_2=\operatorname{supp}(\boldsymbol\psi)$, with
$s_1=|S_1|$, $s_2=|S_2|$, and $s_1+s_2\geq1$.
Write
$\boldsymbol\theta=(\boldsymbol\gamma^\top,\boldsymbol\psi^\top)^\top$, $\tilde{\boldsymbol\theta}_j= (\tilde{\boldsymbol\gamma}_j^\top,\tilde{\boldsymbol\psi}_j^\top)^\top$, and $\tilde{\boldsymbol\beta}^{\mathrm H}_j =\tilde{\boldsymbol\gamma}_j+\tilde{\boldsymbol\psi}_j$.
Thus $\boldsymbol\beta=\boldsymbol\gamma+\boldsymbol\psi$ is the expectile coefficient.
For the following theorem, assume that $\boldsymbol\theta$ and $\tilde{\boldsymbol\theta}_j$, $j=1,\ldots,b$, belong to the $\ell_1$ ball $\{\boldsymbol u\in\mathbb R^{2p}\,\vert\,\|\boldsymbol u\|_1\leq R_{\mathrm H}\}$, where $R_{\mathrm H}>0$ may depend on $N_1$ and $p$.

\begin{assumption}\label{en:hetero-additional}
In model~\eqref{hetero}, there exist fixed constants $c_6,c_7>0$ such that $c_6\leq \boldsymbol x_{ji}^{\top}\boldsymbol\omega$ almost surely and $\|\boldsymbol\omega\|_2\leq c_7$.
Moreover,
$\kappa_\tau=\frac{1+4\underline\tau-\sqrt{1+16\underline\tau^2}}{2}$ and
$\kappa_{\mathrm H}:=\kappa_\tau c_4-\frac{3\mu}{4}>0$.
\end{assumption}

\begin{theorem}\label{en:hetero-high-dimensional-bound}
Suppose that model~\eqref{hetero} and Assumptions~\ref{en:high-dimensional-errors}--\ref{en:hetero-additional} hold, $b=o(\log N_b)$, and $p,N_1\to\infty$.
Let $s_{\mathrm H}=s_1+s_2$. Assume that
\begin{align*}
N_1\geq CR_{\mathrm H}^2\log p,\qquad
\frac{K_x^3s_{\mathrm H}^2\sqrt{\log p}}{\sqrt{N_1}}=o(1),\qquad
\frac{K_xs_{\mathrm H}n_j\sqrt{\log p}}{N_{j-1}\sqrt{N_j}}=o(1),
\quad j=2,\ldots,b,
\end{align*}
where $C>0$ is sufficiently large and may depend on the fixed model parameters, including $c_7$.
There exist positive constants $C_{\lambda,1},\ldots,C_{\lambda,b}$ such that, with
$\lambda_j=C_{\lambda,j}\sqrt{\log p/N_j}$, the following bounds hold simultaneously for all $j=1,\ldots,b$ with probability at least $1-p^{-2}$:
\begin{align*}
\|\tilde{\boldsymbol\theta}_j-\boldsymbol\theta\|_1
\leq d_1^{(j)}s_{\mathrm H}\lambda_j,\quad
\|\tilde{\boldsymbol\theta}_j-\boldsymbol\theta\|_2
\leq d_2^{(j)}\sqrt{s_{\mathrm H}}\lambda_j,\quad
\frac1{N_j}\sum_{k=1}^j
\|\boldsymbol X_k(\tilde{\boldsymbol\beta}^{\mathrm H}_j-\boldsymbol\beta)\|_2^2
\leq d_3^{(j)}s_{\mathrm H}\lambda_j^2.
\end{align*}
\end{theorem}

\setcounter{topnumber}{4}
\setcounter{bottomnumber}{3}
\setcounter{totalnumber}{6}
\renewcommand{\topfraction}{0.95}
\renewcommand{\bottomfraction}{0.9}
\renewcommand{\textfraction}{0.05}
\renewcommand{\floatpagefraction}{0.8}
\setlength{\textfloatsep}{12pt plus 2pt minus 2pt}
\setlength{\floatsep}{10pt plus 2pt minus 2pt}
\setlength{\intextsep}{10pt plus 2pt minus 2pt}
\section{Simulation studies}\label{en:simulation}
In this section, we compare the proposed online methods with offline estimators for expectile regression and heteroscedasticity detection. Both low and high dimensional settings are considered.

\subsection{Online low dimensional expectile regression}\label{en:homogeneous-streaming-simulation}
The first two settings assess online expectile estimation for streaming data and large datasets. \mbox{REN-EWS} in Algorithm~\ref{en:online-homogeneous} is compared with full data fits using Broyden Fletcher Goldfarb Shanno (BFGS) optimization \citep{nocedal2006numerical} and IRLS \citep{efron1991regression}. In both settings, the online estimator is initialized by fitting the first batch using BFGS.

\textbf{Setting 1} (fixed $n_b$). We set $p=10$, $\tau=0.7$, and $B=1000$ batches of size $n_b=100$, so that $N_b=100b$. The covariate vector is $\boldsymbol{x}_{ji}=(1,\boldsymbol{z}_{ji}^{\top})^{\top}$, where $\boldsymbol{z}_{ji}\sim N_{p-1}(\boldsymbol{0},\boldsymbol{\Sigma}_{p-1})$ and $\boldsymbol{\Sigma}_{p-1}=(0.3^{|k-l|})_{k,l=1}^{p-1}$. The latent covariates and raw errors are generated independently across observations and independently of each other. Responses are generated as $y_{ji}=\boldsymbol{x}_{ji}^{\top}\boldsymbol{\beta}^{0}+\sigma(\boldsymbol{x}_{ji})(\epsilon_{ji}-e_\tau(\epsilon_{ji}))$, with $\boldsymbol{\beta}^{0}=(1,2,3,1,5,1,2,3,1,5)^{\top}$. We consider $\sigma(\boldsymbol{x}_{ji})=1$ and $\sigma(\boldsymbol{x}_{ji})=0.5(1+|x_{ji,7}|)$ for homoscedastic and heteroscedastic errors respectively, combined with $\epsilon_{ji}\sim N(0,1)$ or $t(5)$. For a coefficient vector $\boldsymbol{\theta}^{0}\in\mathbb{R}^{p}$, estimation accuracy is measured by $\mathrm{MAE}_{\boldsymbol{\theta}}=p^{-1}\|\hat{\boldsymbol{\theta}}-\boldsymbol{\theta}^{0}\|_1$, averaged over replications. CL and CP denote the average length and empirical coverage of nominal 95\% marginal confidence intervals, averaged across coordinates and replications. Results are based on 500 Monte Carlo replications.

\begin{table}[!htbp]
\centering
\small
\begin{threeparttable}
\renewcommand{\arraystretch}{1.15}
\setlength{\tabcolsep}{4pt}
\caption{Estimation and inference for $\boldsymbol{\beta}$ under homoscedasticity in Setting~1 with $\tau=0.7$ and $n_b=100$.}
\label{en:set1-homo-tau07}
\begin{tabular}{llrrrrrrrrr}
\toprule
\multirow{2}{*}{Error} & \multirow{2}{*}{$b$} & \multicolumn{3}{c}{\mbox{REN-EWS}} & \multicolumn{3}{c}{BFGS} & \multicolumn{3}{c}{IRLS} \\
\cmidrule(lr){3-5}\cmidrule(lr){6-8}\cmidrule(lr){9-11}
& & MAE & CL & CP & MAE & CL & CP & MAE & CL & CP \\
\midrule
\multirow{8}{*}{$N(0,1)$} & 10 & 2.66 & 0.1343 & 0.9446 & 2.63 & 0.1363 & 0.9474 & 2.63 & 0.1363 & 0.9474 \\
 & 50 & 1.14 & 0.0608 & 0.9516 & 1.13 & 0.0611 & 0.9534 & 1.13 & 0.0611 & 0.9534 \\
 & 100 & 0.81 & 0.0431 & 0.9526 & 0.81 & 0.0432 & 0.9538 & 0.81 & 0.0432 & 0.9538 \\
 & 200 & 0.57 & 0.0305 & 0.9582 & 0.57 & 0.0306 & 0.9588 & 0.57 & 0.0306 & 0.9588 \\
 & 300 & 0.47 & 0.0249 & 0.9526 & 0.46 & 0.0250 & 0.9530 & 0.46 & 0.0250 & 0.9530 \\
 & 500 & 0.36 & 0.0193 & 0.9540 & 0.36 & 0.0193 & 0.9540 & 0.36 & 0.0193 & 0.9540 \\
 & 800 & 0.29 & 0.0153 & 0.9494 & 0.29 & 0.0153 & 0.9502 & 0.29 & 0.0153 & 0.9502 \\
 & 1000 & 0.26 & 0.0137 & 0.9528 & 0.26 & 0.0137 & 0.9530 & 0.26 & 0.0137 & 0.9530 \\
\midrule
\multirow{8}{*}{$t(5)$} & 10 & 3.43 & 0.1790 & 0.9512 & 3.39 & 0.1821 & 0.9548 & 3.39 & 0.1821 & 0.9548 \\
 & 50 & 1.53 & 0.0816 & 0.9524 & 1.52 & 0.0821 & 0.9540 & 1.52 & 0.0821 & 0.9540 \\
 & 100 & 1.07 & 0.0579 & 0.9558 & 1.06 & 0.0581 & 0.9572 & 1.06 & 0.0581 & 0.9572 \\
 & 200 & 0.76 & 0.0409 & 0.9562 & 0.76 & 0.0410 & 0.9566 & 0.76 & 0.0410 & 0.9566 \\
 & 300 & 0.63 & 0.0334 & 0.9520 & 0.63 & 0.0335 & 0.9524 & 0.63 & 0.0335 & 0.9524 \\
 & 500 & 0.48 & 0.0259 & 0.9554 & 0.47 & 0.0259 & 0.9556 & 0.47 & 0.0259 & 0.9556 \\
 & 800 & 0.38 & 0.0205 & 0.9592 & 0.37 & 0.0205 & 0.9592 & 0.37 & 0.0205 & 0.9592 \\
 & 1000 & 0.34 & 0.0183 & 0.9548 & 0.34 & 0.0183 & 0.9556 & 0.34 & 0.0183 & 0.9556 \\
\bottomrule
\end{tabular}
\begin{tablenotes}
\footnotesize
\item Note. MAE values are multiplied by $10^2$.
\end{tablenotes}
\end{threeparttable}
\end{table}

\begin{table}[!htbp]
\centering
\small
\begin{threeparttable}
\renewcommand{\arraystretch}{1.15}
\setlength{\tabcolsep}{4pt}
\caption{Estimation and inference for $\boldsymbol{\beta}$ under heteroscedasticity in Setting~1 with $\tau=0.7$ and $n_b=100$.}
\label{en:set1-hetero-tau07}
\begin{tabular}{llrrrrrrrrr}
\toprule
\multirow{2}{*}{Error} & \multirow{2}{*}{$b$} & \multicolumn{3}{c}{\mbox{REN-EWS}} & \multicolumn{3}{c}{BFGS} & \multicolumn{3}{c}{IRLS} \\
\cmidrule(lr){3-5}\cmidrule(lr){6-8}\cmidrule(lr){9-11}
& & MAE & CL & CP & MAE & CL & CP & MAE & CL & CP \\
\midrule
\multirow{8}{*}{$N(0,1)$} & 10 & 2.67 & 0.1312 & 0.9432 & 2.66 & 0.1334 & 0.9472 & 2.66 & 0.1334 & 0.9472 \\
 & 50 & 1.15 & 0.0596 & 0.9496 & 1.14 & 0.0599 & 0.9518 & 1.14 & 0.0599 & 0.9518 \\
 & 100 & 0.81 & 0.0423 & 0.9520 & 0.81 & 0.0424 & 0.9530 & 0.81 & 0.0424 & 0.9530 \\
 & 200 & 0.57 & 0.0299 & 0.9590 & 0.57 & 0.0300 & 0.9592 & 0.57 & 0.0300 & 0.9592 \\
 & 300 & 0.47 & 0.0245 & 0.9546 & 0.47 & 0.0245 & 0.9554 & 0.47 & 0.0245 & 0.9554 \\
 & 500 & 0.37 & 0.0190 & 0.9538 & 0.37 & 0.0190 & 0.9534 & 0.37 & 0.0190 & 0.9534 \\
 & 800 & 0.29 & 0.0150 & 0.9492 & 0.29 & 0.0150 & 0.9488 & 0.29 & 0.0150 & 0.9488 \\
 & 1000 & 0.26 & 0.0134 & 0.9510 & 0.26 & 0.0134 & 0.9510 & 0.26 & 0.0134 & 0.9510 \\
\midrule
\multirow{8}{*}{$t(5)$} & 10 & 3.43 & 0.1745 & 0.9510 & 3.41 & 0.1781 & 0.9562 & 3.41 & 0.1781 & 0.9562 \\
 & 50 & 1.53 & 0.0799 & 0.9536 & 1.53 & 0.0806 & 0.9546 & 1.53 & 0.0806 & 0.9546 \\
 & 100 & 1.09 & 0.0568 & 0.9578 & 1.08 & 0.0570 & 0.9592 & 1.08 & 0.0570 & 0.9592 \\
 & 200 & 0.77 & 0.0402 & 0.9544 & 0.77 & 0.0404 & 0.9554 & 0.77 & 0.0404 & 0.9554 \\
 & 300 & 0.64 & 0.0329 & 0.9544 & 0.64 & 0.0329 & 0.9552 & 0.64 & 0.0329 & 0.9552 \\
 & 500 & 0.48 & 0.0255 & 0.9586 & 0.48 & 0.0255 & 0.9588 & 0.48 & 0.0255 & 0.9588 \\
 & 800 & 0.38 & 0.0201 & 0.9582 & 0.38 & 0.0201 & 0.9584 & 0.38 & 0.0201 & 0.9584 \\
 & 1000 & 0.34 & 0.0180 & 0.9580 & 0.34 & 0.0180 & 0.9576 & 0.34 & 0.0180 & 0.9576 \\
\bottomrule
\end{tabular}
\begin{tablenotes}
\footnotesize
\item Note. MAE values are multiplied by $10^2$.
\end{tablenotes}
\end{threeparttable}
\end{table}

\begin{figure}[p]
    \centering
    \includegraphics[width=\textwidth,height=0.82\textheight,keepaspectratio]{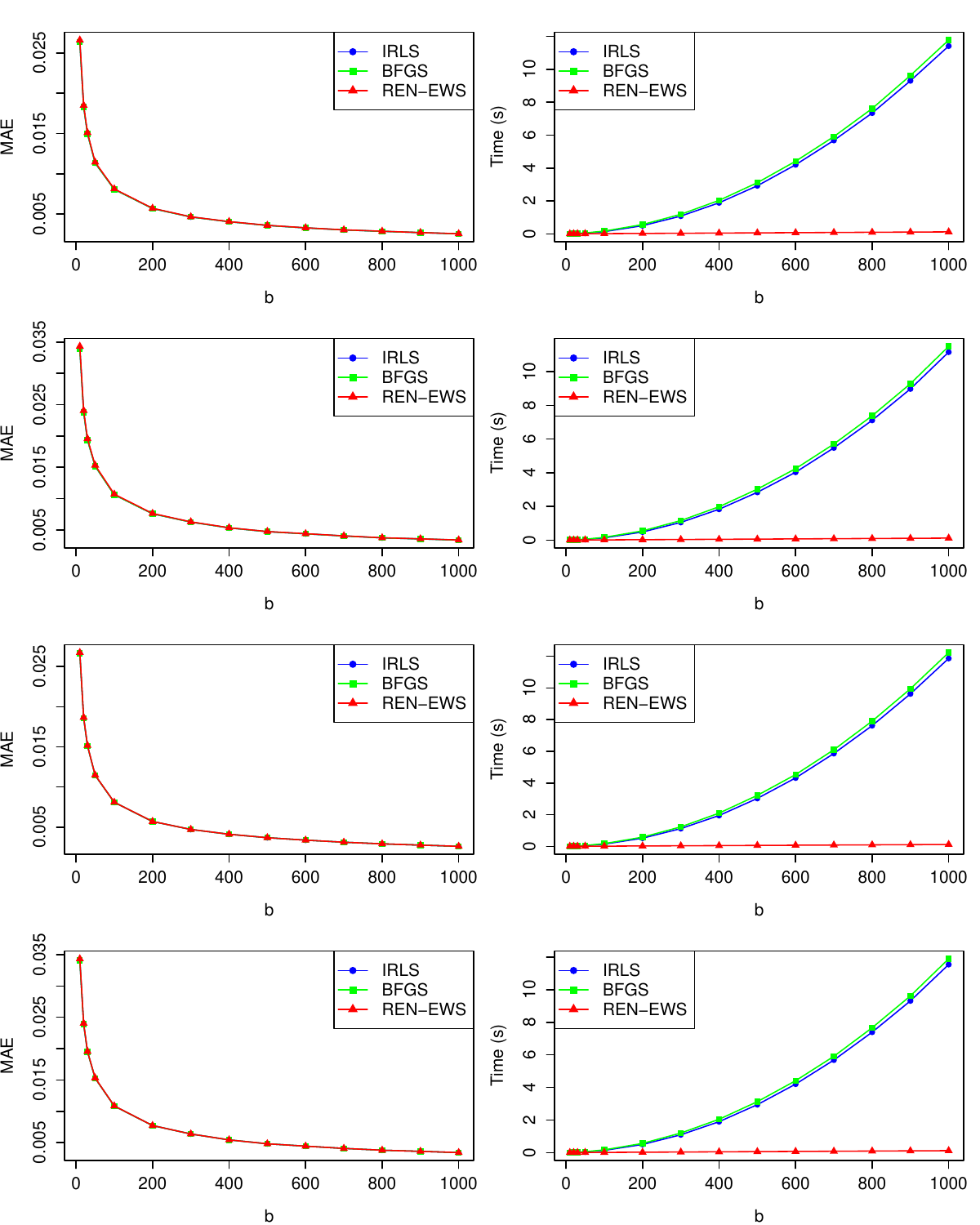} 
    \caption{MAE (left) and computation time in seconds (right) in Setting~1. From top to bottom, the rows correspond to normal and $t(5)$ errors under homoscedasticity, followed by normal and $t(5)$ errors under heteroscedasticity.}
    \label{en:fixed-nb}
\end{figure}

\begingroup\clubpenalty=10000\widowpenalty=10000
Tables~\ref{en:set1-homo-tau07} and~\ref{en:set1-hetero-tau07} show that the MAE, CL, and CP of \mbox{REN-EWS} are close to those of BFGS and IRLS under both homoscedastic and heteroscedastic errors. As $b$ increases, MAE and CL decrease, and CP always remains close to $0.95$ under both error distributions. The coverage results support the asymptotic normal approximation and the proposed covariance estimator. The $t(5)$ errors give larger MAE values and longer confidence intervals than normal errors for all three methods.\par
\endgroup

\begingroup\clubpenalty=10000\widowpenalty=10000
In Figure~\ref{en:fixed-nb}, the MAE curves of the three methods almost overlap. This indicates that using historical summary statistics causes little loss in estimation accuracy. Computation time for BFGS and IRLS increases rapidly with the sample size, whereas cumulative computation time for \mbox{REN-EWS} increases much more slowly. The explicit updates avoid iterative optimization for each new batch. These computational savings motivate Setting~2, where a large dataset is divided into batches while the total sample size is held fixed.\par
\endgroup

\textbf{Setting 2} (fixed $N_b$). We fix $N_b\in\{10^5,10^6,10^7\}$ and vary the number of batches $b$, with $n_b=N_b/b$. Each replication uses the same dataset across partitions. We consider $\tau=0.3$ and $0.9$ for $N_b=10^5$, and $\tau=0.3$ for the two larger sample sizes. The remaining settings are the same as in Setting~1.\par

\begin{table}[!htbp]
\centering
\small
\begin{threeparttable}
\renewcommand{\arraystretch}{1.0}
\setlength{\tabcolsep}{4pt}
\caption{Estimation and inference for $\boldsymbol{\beta}$ and computation time under homoscedasticity in Setting~2 with $N_b=10^5$.}
\label{en:fixed-N-table}
\begin{tabular}{llrrrrrrrr}
\toprule
\multirow{2}{*}{Error} & \multirow{2}{*}{$b$/Method} & \multicolumn{4}{c}{$\tau=0.3$} & \multicolumn{4}{c}{$\tau=0.9$} \\
\cmidrule(lr){3-6}\cmidrule(lr){7-10}
& & MAE & CL & CP & Time & MAE & CL & CP & Time \\
\midrule
\multirow{12}{*}{$N(0,1)$} & 10 & 2.55 & 0.0138 & 0.9506 & 0.21 & 3.06 & 0.0164 & 0.9538 & 0.19 \\
 & 50 & 2.55 & 0.0138 & 0.9506 & 0.07 & 3.07 & 0.0164 & 0.9538 & 0.07 \\
 & 100 & 2.55 & 0.0138 & 0.9506 & 0.07 & 3.07 & 0.0164 & 0.9538 & 0.07 \\
 & 200 & 2.56 & 0.0138 & 0.9506 & 0.07 & 3.08 & 0.0164 & 0.9542 & 0.07 \\
 & 400 & 2.56 & 0.0138 & 0.9506 & 0.08 & 3.08 & 0.0164 & 0.9542 & 0.08 \\
 & 500 & 2.56 & 0.0138 & 0.9506 & 0.09 & 3.09 & 0.0164 & 0.9538 & 0.09 \\
 & 800 & 2.56 & 0.0138 & 0.9504 & 0.11 & 3.09 & 0.0164 & 0.9544 & 0.11 \\
 & 1000 & 2.56 & 0.0138 & 0.9508 & 0.12 & 3.09 & 0.0164 & 0.9542 & 0.12 \\
 & 2000 & 2.56 & 0.0138 & 0.9504 & 0.18 & 3.10 & 0.0164 & 0.9546 & 0.18 \\
 & 4000 & 2.56 & 0.0138 & 0.9504 & 0.31 & 3.12 & 0.0164 & 0.9540 & 0.31 \\
 & BFGS & 2.55 & 0.0138 & 0.9504 & 11.09 & 3.05 & 0.0164 & 0.9542 & 7.98 \\
 & IRLS & 2.55 & 0.0138 & 0.9504 & 10.72 & 3.05 & 0.0164 & 0.9542 & 7.64 \\
\midrule
\multirow{12}{*}{$t(5)$} & 10 & 3.38 & 0.0185 & 0.9578 & 0.21 & 4.98 & 0.0270 & 0.9590 & 0.18 \\
 & 50 & 3.39 & 0.0185 & 0.9580 & 0.07 & 5.00 & 0.0270 & 0.9586 & 0.07 \\
 & 100 & 3.39 & 0.0185 & 0.9582 & 0.06 & 5.01 & 0.0270 & 0.9582 & 0.06 \\
 & 200 & 3.39 & 0.0185 & 0.9578 & 0.07 & 5.02 & 0.0270 & 0.9586 & 0.07 \\
 & 400 & 3.40 & 0.0185 & 0.9578 & 0.08 & 5.03 & 0.0270 & 0.9578 & 0.08 \\
 & 500 & 3.40 & 0.0185 & 0.9580 & 0.09 & 5.03 & 0.0270 & 0.9576 & 0.09 \\
 & 800 & 3.40 & 0.0185 & 0.9578 & 0.11 & 5.04 & 0.0270 & 0.9582 & 0.11 \\
 & 1000 & 3.40 & 0.0185 & 0.9574 & 0.12 & 5.04 & 0.0270 & 0.9578 & 0.12 \\
 & 2000 & 3.40 & 0.0185 & 0.9574 & 0.18 & 5.06 & 0.0270 & 0.9578 & 0.18 \\
 & 4000 & 3.40 & 0.0185 & 0.9580 & 0.31 & 5.08 & 0.0270 & 0.9584 & 0.31 \\
 & BFGS & 3.38 & 0.0185 & 0.9578 & 10.70 & 4.95 & 0.0271 & 0.9594 & 7.48 \\
 & IRLS & 3.38 & 0.0185 & 0.9578 & 10.34 & 4.95 & 0.0271 & 0.9594 & 7.14 \\
\bottomrule
\end{tabular}
\begin{tablenotes}
\footnotesize
\item Note. MAE values are multiplied by $10^3$, and time is in seconds.
\end{tablenotes}
\end{threeparttable}
\end{table}

\begin{figure}[p]
    \centering
    \includegraphics[width=\textwidth,height=0.82\textheight,keepaspectratio]{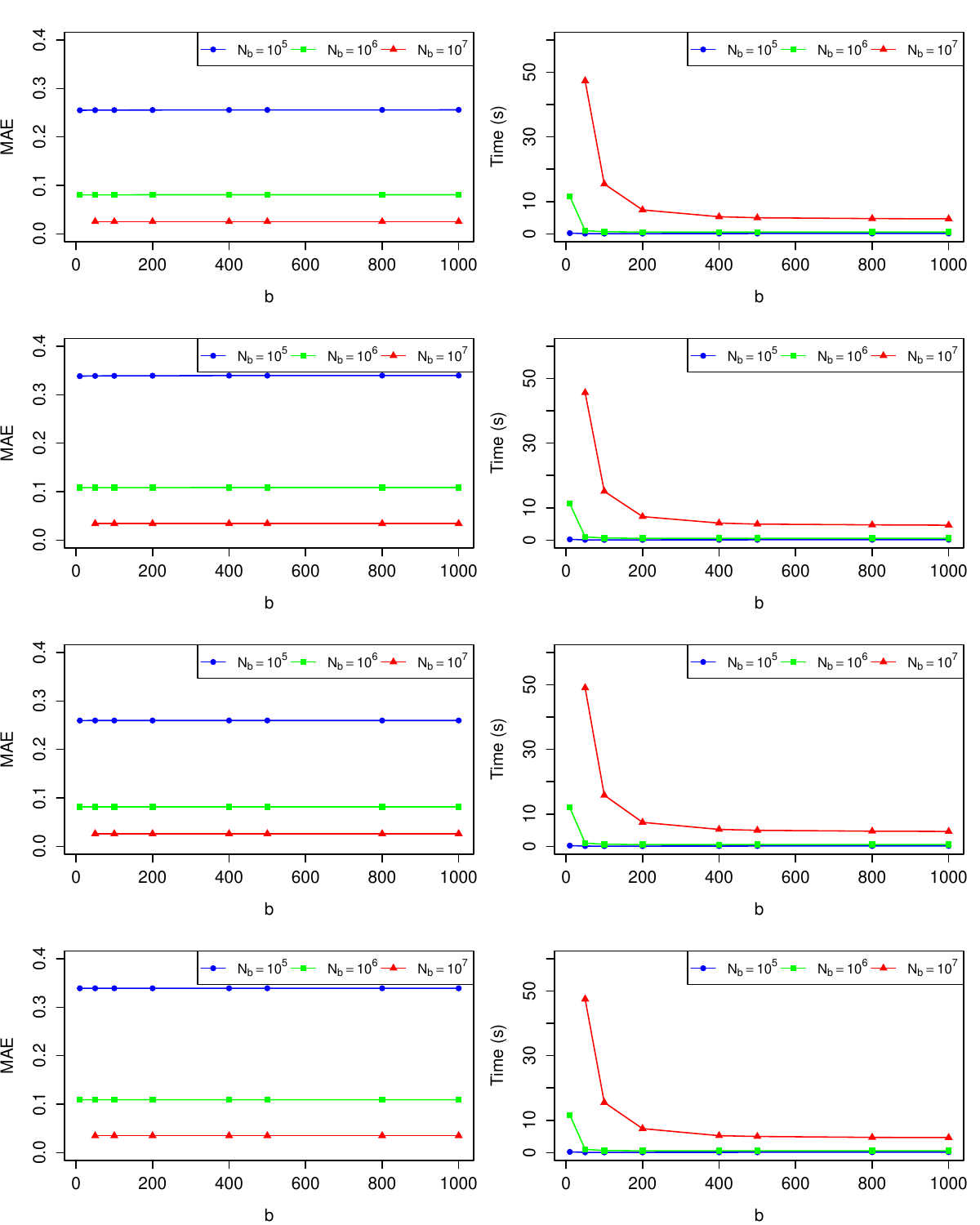} 
    \caption{MAE (left) and computation time in seconds (right) for \mbox{REN-EWS} in Setting~2 at $\tau=0.3$. Rows follow the order in Figure~\ref{en:fixed-nb}. MAE values are multiplied by $10^2$.}
    \label{en:fixed-N}
\end{figure}
\begingroup\clubpenalty=10000
For fixed $N_b$, Table~\ref{en:fixed-N-table} shows that MAE, CL, and CP change little as $b$ increases. Even with only 25 observations per batch at $b=4000$, \mbox{REN-EWS} retains estimation accuracy comparable to offline fitting. CP also remains close to the nominal level of $0.95$ at both expectile levels, supporting reliable inference with small batches. Computation time first decreases and then increases with $b$, but \mbox{REN-EWS} requires much less computation time than BFGS and IRLS for all values of $b$ considered.\par
\endgroup
Figure~\ref{en:fixed-N} shows that MAE changes little with $b$ for a fixed $N_b$ and decreases as $N_b$ increases. When batches are large, increasing $b$ reduces the time needed to fit the first batch. When batches are small, further increasing $b$ requires more updates and can increase computation time. The shortest computation times in these experiments are obtained with batch sizes no larger than $10^4$, giving a useful guideline for choosing the batch size. These results show that processing large datasets in batches substantially reduces computation time while maintaining estimation accuracy.\par

\FloatBarrier
\subsection{Online low dimensional heteroscedasticity detection}\label{en:hetero-low-dimensional-simulation}
The next experiment concerns estimation and inference for covariate effects that contribute to heteroscedasticity. The proposed online procedure \mbox{REN-HWS} combines Algorithm~\ref{en:online-homogeneous} with cumulative least squares. Since BFGS and IRLS give similar results in Settings~1 and~2, we omit BFGS from this comparison. We compare \mbox{REN-HWS} with an offline procedure using IRLS for $\boldsymbol{\beta}$ and least squares for $\boldsymbol{\gamma}$.

\textbf{Setting 3} (Detect heteroscedasticity). We consider the linear scale model of heteroscedasticity in~\eqref{hetero}, replacing the seventh covariate in Setting~1 by $x_{ji,7}=\Phi(z_{ji,6})$, where $\Phi$ is the standard normal distribution function. Responses are generated as $y_{ji}=\boldsymbol{x}_{ji}^{\top}\boldsymbol{\gamma}^{0}+x_{ji,7}\epsilon_{ji}$, with $\boldsymbol{\gamma}^{0}=(1,2,3,5,1,1,2,3,5,1)^{\top}$. Thus $\boldsymbol{\psi}^{0}=e_{\tau}(\epsilon_{ji})\boldsymbol{e}_{7}$ and $\boldsymbol{\beta}^{0}=\boldsymbol{\gamma}^{0}+\boldsymbol{\psi}^{0}$, where $\boldsymbol{e}_{7}$ is the seventh coordinate vector. Only the seventh covariate contributes to heteroscedasticity, and it also affects the conditional mean. The remaining settings are the same as in Setting~1.

\begin{table}[!htbp]
\centering
\begin{threeparttable}
\footnotesize
\setlength{\tabcolsep}{2.3pt}
\renewcommand{\arraystretch}{1.16}
\caption{Estimation and inference for $\boldsymbol{\beta}$, $\boldsymbol{\gamma}$, and $\boldsymbol{\psi}$ in Setting~3 with normal errors.}
\label{en:hetero-low-dimensional-normal}
\begin{tabular}{c l *{12}{r}}
\toprule
\multirow{2}{*}{$b$} & \multirow{2}{*}{Method} & \multicolumn{3}{c}{$\boldsymbol{\beta}$} & \multicolumn{3}{c}{$\boldsymbol{\gamma}$} & \multicolumn{3}{c}{$\boldsymbol{\psi}$} & \multicolumn{3}{c}{$\psi_7$} \\
\cmidrule(lr){3-5}\cmidrule(lr){6-8}\cmidrule(lr){9-11}\cmidrule(l){12-14}
 & & MAE & CL & CP & MAE & CL & CP & MAE & CL & CP & MAE & CL & CP \\
\midrule
10 & \mbox{REN-HWS} & 2.16 & 0.1023 & 0.9394 & 2.07 & 0.1002 & 0.9426 & 0.56 & 0.0257 & 0.9298 & 1.63 & 0.0735 & 0.924 \\
 & IRLS & 2.17 & 0.1041 & 0.9426 & 2.07 & 0.1013 & 0.9450 & 0.58 & 0.0264 & 0.9390 & 1.74 & 0.0753 & 0.916 \\
\addlinespace[1pt]
50 & \mbox{REN-HWS} & 0.96 & 0.0464 & 0.9470 & 0.93 & 0.0452 & 0.9486 & 0.24 & 0.0116 & 0.9494 & 0.67 & 0.0333 & 0.950 \\
 & IRLS & 0.96 & 0.0468 & 0.9494 & 0.93 & 0.0454 & 0.9492 & 0.24 & 0.0117 & 0.9506 & 0.69 & 0.0337 & 0.946 \\
\addlinespace[1pt]
100 & \mbox{REN-HWS} & 0.67 & 0.0329 & 0.9504 & 0.65 & 0.0320 & 0.9498 & 0.17 & 0.0082 & 0.9456 & 0.50 & 0.0236 & 0.942 \\
 & IRLS & 0.67 & 0.0331 & 0.9518 & 0.65 & 0.0321 & 0.9506 & 0.17 & 0.0083 & 0.9476 & 0.51 & 0.0238 & 0.948 \\
\addlinespace[1pt]
200 & \mbox{REN-HWS} & 0.48 & 0.0233 & 0.9528 & 0.46 & 0.0227 & 0.9530 & 0.12 & 0.0058 & 0.9490 & 0.35 & 0.0167 & 0.950 \\
 & IRLS & 0.48 & 0.0234 & 0.9538 & 0.46 & 0.0227 & 0.9534 & 0.12 & 0.0059 & 0.9504 & 0.35 & 0.0168 & 0.950 \\
\addlinespace[1pt]
300 & \mbox{REN-HWS} & 0.39 & 0.0190 & 0.9452 & 0.38 & 0.0185 & 0.9506 & 0.10 & 0.0048 & 0.9454 & 0.27 & 0.0137 & 0.944 \\
 & IRLS & 0.39 & 0.0191 & 0.9480 & 0.38 & 0.0185 & 0.9508 & 0.10 & 0.0048 & 0.9476 & 0.27 & 0.0137 & 0.942 \\
\addlinespace[1pt]
500 & \mbox{REN-HWS} & 0.30 & 0.0148 & 0.9502 & 0.29 & 0.0143 & 0.9496 & 0.08 & 0.0037 & 0.9460 & 0.21 & 0.0106 & 0.946 \\
 & IRLS & 0.30 & 0.0148 & 0.9508 & 0.29 & 0.0144 & 0.9496 & 0.07 & 0.0037 & 0.9476 & 0.21 & 0.0106 & 0.942 \\
\addlinespace[1pt]
800 & \mbox{REN-HWS} & 0.25 & 0.0117 & 0.9392 & 0.24 & 0.0113 & 0.9420 & 0.06 & 0.0029 & 0.9456 & 0.17 & 0.0084 & 0.956 \\
 & IRLS & 0.25 & 0.0117 & 0.9408 & 0.24 & 0.0113 & 0.9422 & 0.06 & 0.0029 & 0.9456 & 0.17 & 0.0084 & 0.948 \\
\addlinespace[1pt]
1000 & \mbox{REN-HWS} & 0.22 & 0.0105 & 0.9442 & 0.21 & 0.0101 & 0.9474 & 0.05 & 0.0026 & 0.9478 & 0.14 & 0.0075 & 0.962 \\
 & IRLS & 0.22 & 0.0105 & 0.9464 & 0.21 & 0.0101 & 0.9474 & 0.05 & 0.0026 & 0.9500 & 0.14 & 0.0075 & 0.966 \\
\bottomrule
\end{tabular}
\begin{tablenotes}
\footnotesize
\item Note. MAE values are multiplied by $10^2$.
\end{tablenotes}
\end{threeparttable}
\end{table}

Tables~\ref{en:hetero-low-dimensional-normal} and~\ref{en:hetero-low-dimensional-t5} show that the close agreement between online and offline estimation also holds for $\boldsymbol{\psi}=\boldsymbol{\beta}-\boldsymbol{\gamma}$. Both procedures give similar estimation errors and confidence interval lengths for this difference. The nonzero coefficient $\psi_7$ measures the heteroscedasticity effect of a covariate that also affects the conditional mean. As $b$ increases, the estimation error for $\psi_7$ decreases and its online confidence intervals become shorter. Their lengths remain close to those from full data fitting, and coverage approaches the nominal level of $0.95$ under both error distributions. Since nonzero components of $\boldsymbol{\psi}$ identify covariates that contribute to heteroscedasticity, these interval estimates provide a basis for detecting such covariates online. These results show that online updating provides inference comparable to full data fitting for heteroscedasticity effects, even when the same covariates also affect the mean.

\begin{table}[!htbp]
\centering
\begin{threeparttable}
\footnotesize
\setlength{\tabcolsep}{2.3pt}
\renewcommand{\arraystretch}{1.16}
\caption{Estimation and inference for $\boldsymbol{\beta}$, $\boldsymbol{\gamma}$, and $\boldsymbol{\psi}$ in Setting~3 with $t(5)$ errors.}
\label{en:hetero-low-dimensional-t5}
\begin{tabular}{c l *{12}{r}}
\toprule
\multirow{2}{*}{$b$} & \multirow{2}{*}{Method} & \multicolumn{3}{c}{$\boldsymbol{\beta}$} & \multicolumn{3}{c}{$\boldsymbol{\gamma}$} & \multicolumn{3}{c}{$\boldsymbol{\psi}$} & \multicolumn{3}{c}{$\psi_7$} \\
\cmidrule(lr){3-5}\cmidrule(lr){6-8}\cmidrule(lr){9-11}\cmidrule(l){12-14}
 & & MAE & CL & CP & MAE & CL & CP & MAE & CL & CP & MAE & CL & CP \\
\midrule
10 & \mbox{REN-HWS} & 2.82 & 0.1363 & 0.9448 & 2.61 & 0.1292 & 0.9502 & 0.84 & 0.0376 & 0.9310 & 2.50 & 0.1075 & 0.896 \\
 & IRLS & 2.84 & 0.1392 & 0.9486 & 2.61 & 0.1306 & 0.9524 & 0.86 & 0.0388 & 0.9346 & 2.63 & 0.1105 & 0.886 \\
\addlinespace[1pt]
50 & \mbox{REN-HWS} & 1.27 & 0.0622 & 0.9558 & 1.18 & 0.0584 & 0.9554 & 0.37 & 0.0173 & 0.9432 & 1.12 & 0.0497 & 0.912 \\
 & IRLS & 1.27 & 0.0628 & 0.9560 & 1.18 & 0.0586 & 0.9560 & 0.37 & 0.0176 & 0.9430 & 1.15 & 0.0504 & 0.908 \\
\addlinespace[1pt]
100 & \mbox{REN-HWS} & 0.87 & 0.0441 & 0.9546 & 0.82 & 0.0413 & 0.9528 & 0.25 & 0.0123 & 0.9522 & 0.73 & 0.0354 & 0.948 \\
 & IRLS & 0.87 & 0.0445 & 0.9554 & 0.82 & 0.0414 & 0.9536 & 0.25 & 0.0125 & 0.9506 & 0.74 & 0.0357 & 0.934 \\
\addlinespace[1pt]
200 & \mbox{REN-HWS} & 0.64 & 0.0313 & 0.9494 & 0.60 & 0.0293 & 0.9462 & 0.18 & 0.0088 & 0.9484 & 0.53 & 0.0251 & 0.950 \\
 & IRLS & 0.64 & 0.0314 & 0.9500 & 0.60 & 0.0293 & 0.9464 & 0.18 & 0.0088 & 0.9516 & 0.53 & 0.0252 & 0.952 \\
\addlinespace[1pt]
300 & \mbox{REN-HWS} & 0.52 & 0.0256 & 0.9492 & 0.49 & 0.0239 & 0.9502 & 0.15 & 0.0072 & 0.9522 & 0.43 & 0.0205 & 0.964 \\
 & IRLS & 0.52 & 0.0257 & 0.9502 & 0.49 & 0.0239 & 0.9502 & 0.15 & 0.0072 & 0.9512 & 0.43 & 0.0206 & 0.956 \\
\addlinespace[1pt]
500 & \mbox{REN-HWS} & 0.40 & 0.0198 & 0.9584 & 0.38 & 0.0185 & 0.9544 & 0.11 & 0.0055 & 0.9504 & 0.32 & 0.0159 & 0.954 \\
 & IRLS & 0.40 & 0.0199 & 0.9596 & 0.38 & 0.0185 & 0.9544 & 0.11 & 0.0056 & 0.9510 & 0.32 & 0.0159 & 0.950 \\
\addlinespace[1pt]
800 & \mbox{REN-HWS} & 0.32 & 0.0157 & 0.9516 & 0.31 & 0.0146 & 0.9478 & 0.09 & 0.0044 & 0.9476 & 0.26 & 0.0126 & 0.946 \\
 & IRLS & 0.32 & 0.0157 & 0.9526 & 0.31 & 0.0146 & 0.9478 & 0.09 & 0.0044 & 0.9476 & 0.26 & 0.0126 & 0.948 \\
\addlinespace[1pt]
1000 & \mbox{REN-HWS} & 0.29 & 0.0140 & 0.9520 & 0.27 & 0.0131 & 0.9506 & 0.08 & 0.0039 & 0.9488 & 0.24 & 0.0112 & 0.942 \\
 & IRLS & 0.29 & 0.0141 & 0.9528 & 0.27 & 0.0131 & 0.9508 & 0.08 & 0.0039 & 0.9496 & 0.24 & 0.0113 & 0.940 \\
\bottomrule
\end{tabular}
\begin{tablenotes}
\footnotesize
\item Note. MAE values are multiplied by $10^2$.
\end{tablenotes}
\end{threeparttable}
\end{table}

\subsection{Online high dimensional expectile regression}\label{en:high-dimensional-expectile-simulation}
We next examine estimation and variable selection in high dimensional expectile regression under both homoscedastic and heteroscedastic errors. The proposed online estimator \mbox{HREN-EWS} in Algorithm~\ref{online variable selection} is compared with offline SALES \citep{gu2016high}.

\textbf{Setting 4} (High dimensional expectile regression). We set $p=200$, $\tau=0.7$, and $b=1000$ batches of size $n_b=100$. The covariate vectors are independently generated as $\boldsymbol{x}_{ji}=(1,\boldsymbol{z}_{ji}^{\top})^{\top}$, where $\boldsymbol{z}_{ji}\sim N_{p-1}(\boldsymbol{0},\boldsymbol{\Sigma}_{p-1})$ and $\boldsymbol{\Sigma}_{p-1}=(0.3^{|k-l|})_{k,l=1}^{p-1}$. Responses are generated as $y_{ji}=\boldsymbol{x}_{ji}^{\top}\boldsymbol{\beta}^{0}+\sigma(\boldsymbol{x}_{ji})(\epsilon_{ji}-e_{\tau}(\epsilon_{ji}))$, with i.i.d.\ errors $\epsilon_{ji}\sim N(0,1)$ independent of the covariates. The coefficient vector is $\boldsymbol{\beta}^{0}=(1,1,1,1,0.7,0.7,0.7,0.5,0.5,0.5,0,\ldots,0)^{\top}$ with ten nonzero components. We consider $\sigma(\boldsymbol{x}_{ji})=1$ and $\sigma(\boldsymbol{x}_{ji})=0.5(1+|x_{ji,7}|)$ for homoscedastic and heteroscedastic errors respectively. Both methods use the SCAD penalty with shape parameter $a=3.7$. For variable selection, FP and FN denote the average numbers of zero coefficients incorrectly selected and nonzero coefficients omitted, respectively. Results are based on 100 Monte Carlo replications.

\begin{table}[!htbp]
\centering
\begin{threeparttable}
\caption{Estimation and variable selection for $\boldsymbol{\beta}$ under homoscedasticity and heteroscedasticity in Setting~4.}
\label{en:expectile-high-dimensional-estimation}
\small
\setlength{\tabcolsep}{3pt}
\renewcommand{\arraystretch}{1.05}
\begin{tabular*}{\textwidth}{@{\extracolsep{\fill}}rlcrrcrr@{}}
\toprule
\multirow{2}{*}{$b$} & \multirow{2}{*}{Method} & \multicolumn{3}{c}{Homo} & \multicolumn{3}{c}{Hetero} \\
\cmidrule(lr){3-5}\cmidrule(lr){6-8}
& & MAE & FP & FN & MAE & FP & FN \\
\midrule
5 & \mbox{HREN-EWS} & 3.80 & 0.08 & 0.09 & 3.23 & 0.08 & 0.02 \\
 & SALES & 2.06 & 0.12 & 0.00 & 1.93 & 0.06 & 0.00 \\
\addlinespace[1pt]
10 & \mbox{HREN-EWS} & 2.30 & 0.00 & 0.02 & 1.93 & 0.00 & 0.00 \\
 & SALES & 1.38 & 0.04 & 0.00 & 1.34 & 0.05 & 0.00 \\
\addlinespace[1pt]
50 & \mbox{HREN-EWS} & 0.75 & 0.02 & 0.00 & 0.68 & 0.01 & 0.00 \\
 & SALES & 0.63 & 0.01 & 0.00 & 0.61 & 0.00 & 0.00 \\
\addlinespace[1pt]
100 & \mbox{HREN-EWS} & 0.48 & 0.01 & 0.00 & 0.45 & 0.00 & 0.00 \\
 & SALES & 0.43 & 0.00 & 0.00 & 0.41 & 0.00 & 0.00 \\
\addlinespace[1pt]
200 & \mbox{HREN-EWS} & 0.33 & 0.00 & 0.00 & 0.31 & 0.00 & 0.00 \\
 & SALES & 0.31 & 0.00 & 0.00 & 0.30 & 0.00 & 0.00 \\
\addlinespace[1pt]
300 & \mbox{HREN-EWS} & 0.27 & 0.00 & 0.00 & 0.25 & 0.00 & 0.00 \\
 & SALES & 0.26 & 0.00 & 0.00 & 0.25 & 0.00 & 0.00 \\
\addlinespace[1pt]
500 & \mbox{HREN-EWS} & 0.20 & 0.00 & 0.00 & 0.19 & 0.00 & 0.00 \\
 & SALES & 0.20 & 0.00 & 0.00 & 0.19 & 0.01 & 0.00 \\
\addlinespace[1pt]
800 & \mbox{HREN-EWS} & 0.16 & 0.00 & 0.00 & 0.15 & 0.00 & 0.00 \\
 & SALES & -- & -- & -- & -- & -- & -- \\
\addlinespace[1pt]
1000 & \mbox{HREN-EWS} & 0.13 & 0.00 & 0.00 & 0.13 & 0.00 & 0.00 \\
 & SALES & -- & -- & -- & -- & -- & -- \\
\bottomrule
\end{tabular*}
\begin{tablenotes}[flushleft]
\footnotesize
\item Note. MAE values are multiplied by $10^3$. -- indicates not evaluated.
\end{tablenotes}
\end{threeparttable}
\end{table}

Table~\ref{en:expectile-high-dimensional-estimation} shows that MAE decreases with $b$ for both methods under homoscedastic and heteroscedastic errors. Under homoscedasticity, the difference in MAE between \mbox{HREN-EWS} and SALES becomes smaller as data accumulate. A similar pattern is observed under heteroscedasticity, where the online estimates attain nearly the same MAE values as SALES at later batches. For variable selection, both methods give small FP and FN values even at the early batches. At the reported batches, \mbox{HREN-EWS} recovers the true support in all 100 replications for $b\geq200$ under homoscedasticity and $b\geq100$ under heteroscedasticity. The online method \mbox{HREN-EWS} thus achieves variable selection results comparable to SALES and approaches its estimation accuracy as data accumulate.

\subsection{Online high dimensional heteroscedasticity detection}\label{en:high-dimensional-hetero-simulation}
To assess heteroscedasticity detection in high dimensions, we consider covariates that affect both the conditional mean and heteroscedasticity. The proposed online procedure \mbox{HREN-HWS} in Algorithm~\ref{en:online-hetero-high-dimensional} is compared with offline COSALES regression \citep{gu2016high}.

\textbf{Setting 5} (High dimensional heteroscedasticity detection). We use the linear scale model of heteroscedasticity in~\eqref{hetero} with $\tau=0.9$ and no intercept. The covariates are generated from $\boldsymbol{z}_{ji}\sim N_p(\boldsymbol{0},(0.3^{|k-l|})_{k,l=1}^{p})$, with $x_{ji,7}=\Phi(z_{ji,7})$ and $x_{ji,k}=z_{ji,k}$ for $k\ne7$. The mean coefficient vector $\boldsymbol{\gamma}^{0}$ equals $\boldsymbol{\beta}^{0}$ in Setting~4. We set $\boldsymbol{\omega}^{0}=\boldsymbol{e}_{7}$, so $\boldsymbol{\psi}^{0}=e_{0.9}(\epsilon_{ji})\boldsymbol{e}_{7}$. The remaining settings are the same as in Setting~4.

Table~\ref{en:hetero-high-dimensional-results} shows that MAE decreases with $b$ for $\boldsymbol{\beta}$, $\boldsymbol{\gamma}$, and $\boldsymbol{\psi}$. At the first reported batch, \mbox{HREN-HWS} gives smaller MAE values and fewer false positives than offline COSALES. This suggests that its smaller estimation errors at this stage are partly related to more accurate variable selection. Once both methods recover the true supports, offline COSALES generally has slightly smaller MAE values and the differences tend to diminish as $b$ increases.

\begin{table}[!htbp]
\centering
\begin{threeparttable}
\caption{Estimation and variable selection for $\boldsymbol{\beta}$, $\boldsymbol{\gamma}$, and $\boldsymbol{\psi}$ in Setting~5.}
\label{en:hetero-high-dimensional-results}
\small
\setlength{\tabcolsep}{3pt}
\renewcommand{\arraystretch}{1.05}
\begin{tabular*}{\textwidth}{@{\extracolsep{\fill}}rl*{3}{rrr}@{}}
\toprule
\multirow{2}{*}{$b$} & \multirow{2}{*}{Method} & \multicolumn{3}{c}{$\boldsymbol{\beta}$} & \multicolumn{3}{c}{$\boldsymbol{\gamma}$} & \multicolumn{3}{c}{$\boldsymbol{\psi}$} \\
\cmidrule(lr){3-5}\cmidrule(lr){6-8}\cmidrule(lr){9-11}
& & MAE & FP & FN & MAE & FP & FN & MAE & FP & FN \\
\midrule
5 & \mbox{HREN-HWS} & 1.46 & 0.02 & 0.00 & 1.49 & 0.02 & 0.00 & 0.56 & 0.00 & 0.00 \\
 & COSALES & 2.66 & 4.63 & 0.00 & 2.42 & 4.56 & 0.00 & 1.67 & 0.10 & 0.36 \\
\addlinespace[1pt]
10 & \mbox{HREN-HWS} & 1.00 & 0.00 & 0.00 & 0.99 & 0.00 & 0.00 & 0.31 & 0.00 & 0.00 \\
 & COSALES & 1.26 & 0.82 & 0.00 & 1.21 & 0.82 & 0.00 & 0.16 & 0.00 & 0.01 \\
\addlinespace[1pt]
50 & \mbox{HREN-HWS} & 0.44 & 0.00 & 0.00 & 0.42 & 0.00 & 0.00 & 0.08 & 0.00 & 0.00 \\
 & COSALES & 0.42 & 0.00 & 0.00 & 0.40 & 0.00 & 0.00 & 0.05 & 0.00 & 0.00 \\
\addlinespace[1pt]
100 & \mbox{HREN-HWS} & 0.30 & 0.00 & 0.00 & 0.29 & 0.00 & 0.00 & 0.05 & 0.00 & 0.00 \\
 & COSALES & 0.30 & 0.00 & 0.00 & 0.28 & 0.00 & 0.00 & 0.04 & 0.00 & 0.00 \\
\addlinespace[1pt]
200 & \mbox{HREN-HWS} & 0.21 & 0.00 & 0.00 & 0.20 & 0.00 & 0.00 & 0.03 & 0.00 & 0.00 \\
 & COSALES & 0.20 & 0.00 & 0.00 & 0.20 & 0.00 & 0.00 & 0.03 & 0.00 & 0.00 \\
\addlinespace[1pt]
300 & \mbox{HREN-HWS} & 0.17 & 0.00 & 0.00 & 0.17 & 0.00 & 0.00 & 0.02 & 0.00 & 0.00 \\
 & COSALES & 0.17 & 0.00 & 0.00 & 0.16 & 0.00 & 0.00 & 0.02 & 0.00 & 0.00 \\
\addlinespace[1pt]
500 & \mbox{HREN-HWS} & 0.13 & 0.00 & 0.00 & 0.12 & 0.00 & 0.00 & 0.02 & 0.00 & 0.00 \\
 & COSALES & 0.13 & 0.00 & 0.00 & 0.12 & 0.00 & 0.00 & 0.02 & 0.00 & 0.00 \\
\addlinespace[1pt]
800 & \mbox{HREN-HWS} & 0.10 & 0.00 & 0.00 & 0.10 & 0.00 & 0.00 & 0.01 & 0.00 & 0.00 \\
 & COSALES & -- & -- & -- & -- & -- & -- & -- & -- & -- \\
\addlinespace[1pt]
1000 & \mbox{HREN-HWS} & 0.09 & 0.00 & 0.00 & 0.09 & 0.00 & 0.00 & 0.01 & 0.00 & 0.00 \\
 & COSALES & -- & -- & -- & -- & -- & -- & -- & -- & -- \\
\bottomrule
\end{tabular*}
\begin{tablenotes}[flushleft]
\footnotesize
\item Note. MAE values are multiplied by $10^3$. -- indicates not evaluated.
\end{tablenotes}
\end{threeparttable}
\end{table}

\begingroup\clubpenalty=10000\widowpenalty=10000
Across all replications and reported batches, \mbox{HREN-HWS} correctly identifies $x_7$ as the only covariate contributing to heteroscedasticity. Selecting $x_7$ in both $\boldsymbol{\gamma}$ and $\boldsymbol{\psi}$ distinguishes this covariate from those affecting only the conditional mean. These results show that the proposed procedure detects heteroscedasticity online with estimation accuracy comparable to offline fitting.\par
\endgroup

\section{Real data application}\label{en:real-data}
We illustrate the proposed methods through two real data applications. The Seoul Bike Sharing Demand data are used to examine online estimation and inference in low dimensions, whereas the American Gut Project data are used to study variable selection in high dimensions.

\subsection{Low dimensional analysis of the Seoul Bike Sharing Demand data}
The Seoul Bike Sharing Demand dataset is available from the \href{https://archive.ics.uci.edu/dataset/560/seoul+bike+sharing+demand}{UCI Machine Learning Repository} \citep{sathishkumar2020using,ve2020rule}. It contains 8,760 hourly observations from December 2017 to November 2018. We regress rental counts on hour of day, temperature (${}^\circ$C), relative humidity (\%), wind speed (m/s), visibility (10 m), dew point temperature (${}^\circ$C), and solar radiation (MJ/m$^2$).

The response and seven covariates are standardized using their full sample means and sample standard deviations. An intercept is included. We process the observations chronologically in batches of five consecutive days, giving $b=73$ batches of $n_b=120$ observations. We compare the online estimates from \mbox{REN-EWS} with the offline estimates obtained using BFGS and IRLS. Inference for each coefficient $\beta_k$ is based on the asymptotic normal distribution of its estimator.

\begin{table}[p]
\centering
\begin{threeparttable}
\caption{Estimation and inference results for the Seoul Bike Sharing Demand data at $\tau=0.3$, obtained using \mbox{REN-EWS}, BFGS, and IRLS.}
\label{en:seoul-bike-03}
\setlength{\tabcolsep}{1.85pt}
\renewcommand{\arraystretch}{1.7}
\begin{tabular}{l ccc ccc ccc}
\toprule
\multirow{2}{*}{Covariate}
& \multicolumn{3}{c}{\mbox{REN-EWS}}
& \multicolumn{3}{c}{BFGS}
& \multicolumn{3}{c}{IRLS} \\
\cmidrule(lr){2-4}\cmidrule(lr){5-7}\cmidrule(lr){8-10}
& Est. & SE & $p$ value
& Est. & SE & $p$ value
& Est. & SE & $p$ value \\
\midrule
Intercept             & -0.196 & 0.007 & $<0.001$ & -0.221 & 0.007 & $<0.001$ & -0.221 & 0.007 & $<0.001$ \\
Hour                  &  0.246 & 0.007 & $<0.001$ &  0.248 & 0.008 & $<0.001$ &  0.248 & 0.008 & $<0.001$ \\
Temperature           &  0.430 & 0.083 & $<0.001$ &  0.383 & 0.093 & $<0.001$ &  0.383 & 0.093 & $<0.001$ \\
Humidity              & -0.269 & 0.039 & $<0.001$ & -0.294 & 0.046 & $<0.001$ & -0.294 & 0.046 & $<0.001$ \\
Wind speed            &  0.003 & 0.008 & 0.662    &  0.003 & 0.008 & 0.692    &  0.003 & 0.008 & 0.692    \\
Visibility            &  0.013 & 0.009 & 0.133    &  0.015 & 0.009 & 0.091    &  0.015 & 0.009 & 0.091    \\
Dew point temperature &  0.063 & 0.095 & 0.510    &  0.138 & 0.108 & 0.202    &  0.138 & 0.108 & 0.202    \\
Solar radiation       & -0.068 & 0.011 & $<0.001$ & -0.069 & 0.011 & $<0.001$ & -0.069 & 0.011 & $<0.001$ \\
\bottomrule
\end{tabular}
\end{threeparttable}
\par\vspace{36pt}
\centering
\begin{threeparttable}
\caption{Estimation and inference results for the Seoul Bike Sharing Demand data at $\tau=0.7$, obtained using \mbox{REN-EWS}, BFGS, and IRLS.}
\label{en:seoul-bike-07}
\setlength{\tabcolsep}{1.85pt}
\renewcommand{\arraystretch}{1.7}
\begin{tabular}{l ccc ccc ccc}
\toprule
\multirow{2}{*}{Covariate}
& \multicolumn{3}{c}{\mbox{REN-EWS}}
& \multicolumn{3}{c}{BFGS}
& \multicolumn{3}{c}{IRLS} \\
\cmidrule(lr){2-4}\cmidrule(lr){5-7}\cmidrule(lr){8-10}
& Est. & SE & $p$ value
& Est. & SE & $p$ value
& Est. & SE & $p$ value \\
\midrule
Intercept             &  0.204 & 0.009 & $<0.001$ &  0.239 & 0.009 & $<0.001$ &  0.239 & 0.009 & $<0.001$ \\
Hour                  &  0.324 & 0.008 & $<0.001$ &  0.324 & 0.008 & $<0.001$ &  0.324 & 0.008 & $<0.001$ \\
Temperature           &  0.368 & 0.098 & $<0.001$ &  0.413 & 0.102 & $<0.001$ &  0.413 & 0.102 & $<0.001$ \\
Humidity              & -0.400 & 0.048 & $<0.001$ & -0.382 & 0.051 & $<0.001$ & -0.382 & 0.051 & $<0.001$ \\
Wind speed            &  0.004 & 0.009 & 0.678    &  0.012 & 0.010 & 0.223    &  0.012 & 0.010 & 0.223    \\
Visibility            &  0.040 & 0.011 & $<0.001$ &  0.032 & 0.011 & 0.004    &  0.032 & 0.011 & 0.004    \\
Dew point temperature &  0.364 & 0.114 & 0.001    &  0.284 & 0.120 & 0.018    &  0.284 & 0.120 & 0.018    \\
Solar radiation       & -0.139 & 0.012 & $<0.001$ & -0.145 & 0.011 & $<0.001$ & -0.145 & 0.011 & $<0.001$ \\
\bottomrule
\end{tabular}
\end{threeparttable}
\end{table}
\clearpage

\begingroup\clubpenalty=10000\widowpenalty=10000
Tables~\ref{en:seoul-bike-03} and~\ref{en:seoul-bike-07} show that the online and offline estimates agree in sign at $\tau=0.3$ and $\tau=0.7$. Their estimated standard errors are also comparable. The online and offline procedures yield the same conclusions for testing $H_0\colon\beta_k=0$ at the $0.05$ significance level. The estimated coefficients of hour and temperature are positive at both expectile levels, whereas those of humidity and solar radiation are negative. All four coefficients are statistically significant at the $0.05$ level after adjustment for the remaining covariates. Visibility and dew point temperature have positive coefficient estimates at both levels but are statistically significant only at $\tau=0.7$. The null hypothesis of a zero coefficient for wind speed is not rejected at either level. The estimated coefficients of hour, humidity, and solar radiation are larger in absolute value at $\tau=0.7$ than at $\tau=0.3$.\par
\endgroup

\subsection{High dimensional analysis of the American Gut Project data}\label{en:agp-analysis}
The American Gut Project provides fecal microbiome profiles and participant metadata through Figshare \citep{mcdonald2018american}. We analyze data from 8,040 adults, retaining one observation per participant. BMI is the response. The covariates are 267 genus level abundance variables detected in more than ten participants in the first batch. Observations collected before 2016 are used for the first batch. We then update the model monthly using observations collected from January 2016 to March 2017. We compare \mbox{HREN-EWS} with offline SALES at $\tau=0.3$ and $\tau=0.7$, using the SCAD penalty specified in Setting~4. The offline estimators use all observations.

Tables~\ref{en:agp-coef-03} and~\ref{en:agp-coef-07} report the final coefficient estimates for genera selected by both methods. At $\tau=0.3$, \mbox{HREN-EWS} and SALES select five and seven genera respectively, with all five online selections also selected offline. At $\tau=0.7$, the two methods select nine and thirteen genera respectively, with eight in common.

\begin{table}[!htbp]
\centering
\begin{threeparttable}
\caption{Coefficient estimates for genera selected by both \mbox{HREN-EWS} and SALES in the American Gut Project data at $\tau=0.3$.}
\label{en:agp-coef-03}
\setlength{\tabcolsep}{6pt}
\renewcommand{\arraystretch}{1.1}
\begin{tabular*}{\textwidth}{@{\extracolsep{\fill}}lrr@{}}
\toprule
Genus & \mbox{HREN-EWS} & SALES \\
\midrule
Oscillospira & $-0.4275$ & $-0.4268$ \\
Ruminococcus & $0.3834$ & $0.3747$ \\
Roseburia & $0.3813$ & $0.3757$ \\
Haemophilus & $-0.3506$ & $-0.3458$ \\
Catenibacterium & $0.3520$ & $0.3341$ \\
\bottomrule
\end{tabular*}
\end{threeparttable}
\par\vspace{12pt}
\centering
\begin{threeparttable}
\caption{Coefficient estimates for genera selected by both \mbox{HREN-EWS} and SALES in the American Gut Project data at $\tau=0.7$.}
\label{en:agp-coef-07}
\setlength{\tabcolsep}{6pt}
\renewcommand{\arraystretch}{1.1}
\begin{tabular*}{\textwidth}{@{\extracolsep{\fill}}lrr@{}}
\toprule
Genus & \mbox{HREN-EWS} & SALES \\
\midrule
Oscillospira & $-0.5256$ & $-0.5163$ \\
Ruminococcus & $0.5653$ & $0.5541$ \\
Roseburia & $0.5503$ & $0.5463$ \\
Haemophilus & $-0.4966$ & $-0.5028$ \\
Catenibacterium & $0.4239$ & $0.4240$ \\
Lachnospira & $-0.4210$ & $-0.4199$ \\
Acidaminococcus & $0.4172$ & $0.4162$ \\
Geobacillus & $0.0423$ & $0.0463$ \\
\bottomrule
\end{tabular*}
\end{threeparttable}
\end{table}

\begin{figure}[!htb]
\centering
\includegraphics[width=0.98\textwidth]{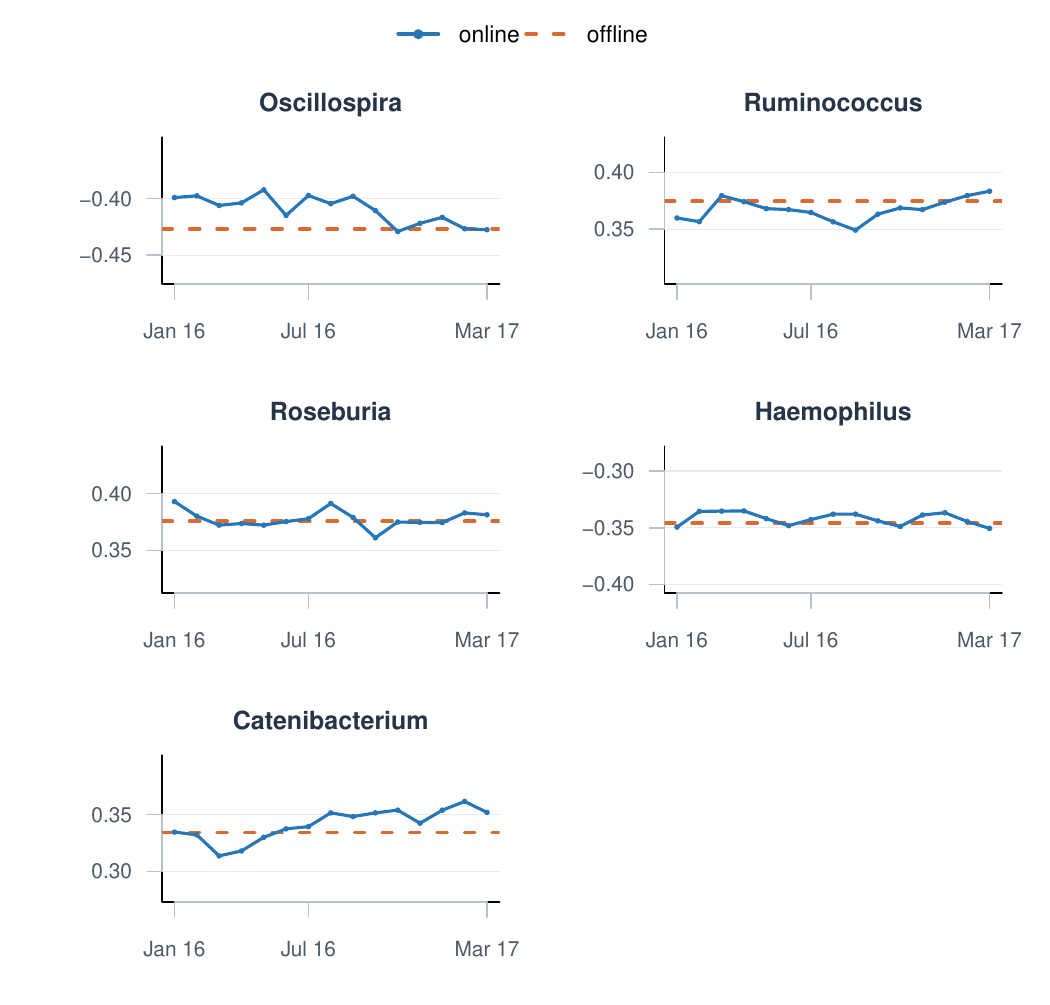}
\caption{Online coefficient estimates (solid lines) and final offline estimates (dashed lines) for jointly selected genera at $\tau=0.3$. Panels have separate vertical scales.}
\label{en:agp-path-03}
\end{figure}

\begin{figure}[!htb]
\centering
\includegraphics[width=0.98\textwidth]{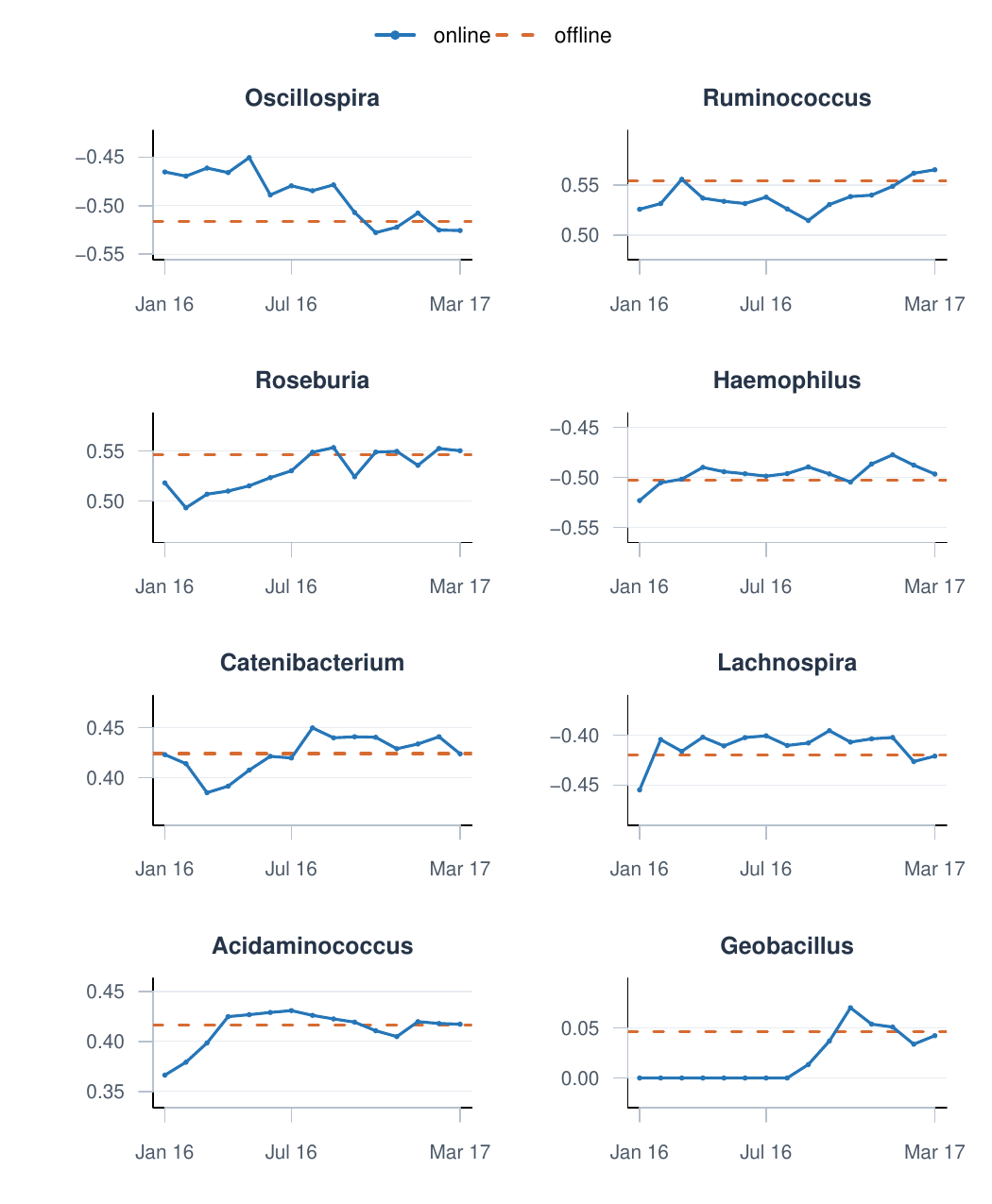}
\caption{Online coefficient estimates (solid lines) and final offline estimates (dashed lines) for jointly selected genera at $\tau=0.7$. Panels have separate vertical scales.}
\label{en:agp-path-07}
\end{figure}

Oscillospira has negative coefficient estimates at both expectile levels, consistent with its negative association with BMI in Bangladeshi adults \citep{osborne2020association} and its enrichment in lean participants \citep{goodrich2014human}. Haemophilus also has negative coefficients at both levels, whereas Ruminococcus, Roseburia, and Catenibacterium have positive coefficients. The positive association of Roseburia with BMI was also reported in a longitudinal weight management study \citep{kumbhare2024longitudinal}. At $\tau=0.7$, both methods additionally select Acidaminococcus with a positive coefficient, consistent with findings from the Bangladeshi and weight management studies \citep{osborne2020association,kumbhare2024longitudinal}. Both methods also select Lachnospira with a negative coefficient and Geobacillus with a small positive coefficient at this level. The five genera selected at both expectile levels have larger absolute coefficient estimates at $\tau=0.7$ than at $\tau=0.3$. At both $\tau=0.3$ and $\tau=0.7$, the online and offline methods select the same main genera associated with BMI and yield similar coefficient estimates. These results show that monthly online updates can recover the main findings of offline analysis.

Figures~\ref{en:agp-path-03} and~\ref{en:agp-path-07} show the monthly online estimates together with the final offline estimates. The five shared genera at $\tau=0.3$ remain selected with unchanged signs throughout updating. At $\tau=0.7$, the same holds for the seven genera other than Geobacillus, which enters the model later. Although the coefficient estimates vary as new observations arrive, their final values are close to the offline estimates.

\FloatBarrier
\section{Discussion}
The proposed weight substitution method addresses the lack of second order differentiability in online expectile regression without smoothing the loss. Using the current batch and historical summaries, the method gives explicit updates in low dimensions. Weight substitution and matrix factorization reduce high dimensional updates to penalized least squares on augmented data. The theoretical results justify weight substitution and establish asymptotic normality with consistent covariance estimation in low dimensions, together with estimation and prediction error bounds in high dimensions. The method further identifies covariates that contribute to heteroscedasticity, including those that also affect the conditional mean. Numerical studies show close agreement with offline fitting and substantial computational savings in low dimensions.

An important extension of the present work is statistical inference in high dimensions. The current high dimensional analysis focuses on penalized estimation and variable selection. One possible approach is to combine weight substitution with an online bias correction. Establishing its asymptotic distribution would require control of both regularization bias and the accumulated weight substitution error. Covariance estimation would also need to use the current batch and historical summaries. Such developments would allow confidence intervals and hypothesis tests for individual expectile coefficients and heteroscedasticity effects.

\section*{Acknowledgements}
 The work is partially supported by National Key R \& D Program of China (No. 2022YFA1003701)

\section*{Declarations}

\paragraph{Conflict of interest} The authors declare that there are no conflict of interest regarding the publication of
this article.

\paragraph{Ethical approval} This research does not involve human or  animal participants.

\FloatBarrier
\begingroup
\hypersetup{hidelinks}
\small
\setstretch{1.1}
\clubpenalty=10000
\widowpenalty=10000
\setlength{\bibsep}{0.5\baselineskip}
\bibliography{reference}
\endgroup

\end{document}